\documentclass[11pt]{article}

\usepackage{amsmath,amssymb}
\usepackage{enumitem}
\usepackage[margin=2.5cm]{geometry}
\usepackage[colorlinks=true,  linkcolor=blue,  citecolor=blue,  urlcolor=blue]{hyperref}

\newcommand{\ii}{\mathrm{i}}
\newcommand{\Tr}{\mathrm{Tr}}

\begin{document}

\begin{titlepage}

\begin{Large}
\vspace{10mm}
\begin{center}
{\bf Fuzzy-Sphere Thermodynamics in the IKKT Matrix Model: Mass Terms and Black-Hole Comparison}
\end{center}
\end{Large}
\vspace{10mm}

\begin{center}
 Koichiro M{\sc atsumoto}$^{1), 2)}$
 \footnote{E-mail address: matsumoto.koichiro@musashi.ed.jp}\\
 \vspace{5mm}
 $^{1)}$
 {\it Musashi High School and Junior High School}\\
 {\it Nerima, Tokyo 176-8535, Japan}\\
 $^{2)}$
  {\it Waseda Junior and Senior High School}\\
 {\it Shinjuku, Tokyo 162-8654, Japan}\\
\end{center}
\vspace{5mm}

\begin{abstract}
Can the IKKT matrix model describe black holes? As a step toward answering this question, we study the one-loop thermodynamics of a fuzzy sphere, supported by a Myers term, at finite temperature. We also examine the effect of mass terms of the form generated by compactification. The free energy, entropy and heat capacity are obtained in closed form in a scaling regime. The heat capacity is positive, as for D0 and D2 black holes, in a range of temperatures, and for a sufficiently large mass it remains positive at higher temperatures. We then compare the logarithmic slope $d\ln S/d\ln T$ of the entropy with that of these black holes, identifying the temperature of the black hole with $T=1/\beta$ of the model. To first order in the loop-expansion parameter, the black-hole values are not reached when this parameter is small. They can be reached for larger values if the entropy stays positive, but higher-order terms are then not negligible. We also show that, at the classical radius, the sphere has a lower action than competing backgrounds of equal-size blocks whenever the latter have a one-loop stationary point. Under the stated assumptions, our results are not inconsistent with D0 and D2 thermodynamics in a limited range, but do not reproduce it.
\end{abstract}

\end{titlepage}

\section{Introduction}
\label{sec:intro}

The IKKT matrix model~\cite{ikkt}, a large-$N$ reduced model of ten-dimensional $\mathcal N=1$ super Yang--Mills theory, is a proposed non-perturbative formulation of type IIB superstring theory, and there are several indications that it contains gravity. Already in the original work the long-distance interaction between classical D-brane backgrounds, computed at one loop, was shown to agree with that of type IIB supergravity~\cite{ikkt,ct}. Vertex operators for the massless IIB supergravity multiplet, which contains the graviton, can be constructed from supersymmetric Wilson loops~\cite{kitazawa,iso,kms}. The fluctuations around noncommutative matrix backgrounds couple to an effective metric determined by the background, and on backgrounds with compact fuzzy extra dimensions the Einstein--Hilbert action arises in the one-loop effective action~\cite{steinacker}. In the covariant-derivative interpretation, in which the matrices represent covariant derivatives on a curved space, diffeomorphisms and local Lorentz transformations are part of the unitary symmetry of the model and the Einstein equation can be obtained from its equation of motion~\cite{hkk}; the emergence of the gravitational field and of diffeomorphism invariance is discussed further in Ref.~\cite{hks}. For the undeformed model the lowest BPS multiplet of gauge-invariant operators has been identified with the Kaluza--Klein fluctuations of Euclidean type IIB supergravity on the D($-1$)-instanton background~\cite{cs1,cs2}. For a supersymmetric mass deformation of the model, the polarized IKKT model~\cite{bonelli,hl1}, the fuzzy-sphere vacua are in one-to-one correspondence with smooth Euclidean type IIB supergravity solutions~\cite{kmpvz1,kmpvz2}; explicit global solutions of this type have been constructed in Ref.~\cite{dgu}.

If the model describes gravity, it should also describe black holes, the physically most important gravitational objects, whose thermodynamics is the sharpest test of a quantum theory of gravity.
The BFSS matrix model~\cite{bfss}, the one-dimensional counterpart of the IKKT model, shows that this is a realistic expectation. It describes D0-branes, and in the corresponding regime of large $N$ and strong coupling its thermodynamics is that of the near-extremal D0-brane black hole~\cite{maldacena,kt,imsy}, with the entropy and the energy scaling as $T^{9/5}$ and $T^{14/5}$; Monte Carlo studies confirm this~\cite{ahnt,cw}, the precision lattice study reproduces the coefficient of the energy, $E/N^2=7.41\,T^{14/5}$ in units of the 't~Hooft coupling, within the numerical accuracy~\cite{ber}, and the energy has been tested at lower temperatures in the Berenstein--Maldacena--Nastase deformation with small flux~\cite{mcsmc}. Such a comparison down to the coefficient is possible because the duality~\cite{maldacena,imsy} fixes the map between the parameters of the two sides. An analytic approximation to the strongly coupled quantum mechanics already gave an entropy that agrees well with the Bekenstein--Hawking entropy of the dual black hole~\cite{kll1,kll2}. The BFSS model is a quantum mechanics: its thermal state is defined through the Hamiltonian, and the free energy, the entropy and the heat capacity follow directly, which is why it has been applied to black holes since shortly after its proposal~\cite{bfks,horowitz_martinec,kabat_taylor,iizuka,hyakutake}.

The IKKT model has no such structure. Neither time nor space exists in it a priori: the eigenvalues of the bosonic matrices are interpreted as spacetime coordinates~\cite{aoki98,aoki99}. The zero-dimensional model therefore does not provide a physical temperature by itself. The Lorentzian version has been studied as a model in which time and an expanding (3+1)-dimensional spacetime emerge~\cite{knt,nt19,anag}; these studies address the emergence of time and cosmology. The polarized IKKT model has also been analyzed as a canonical ensemble whose inverse temperature is the fourth power of the mass deformation, and shows a first-order transition from the fuzzy sphere to a collection of D-instantons~\cite{hl2}; this temperature is a coupling and not a physical temperature. A finite-temperature formulation was proposed in Ref.~\cite{Laliberte:2023}: the Euclidean time matrix is compactified on a circle with antiperiodic fermions, so that the free energy of a given matrix background can be computed. With it, the question of black holes in the IKKT model can be posed; we address it in the simplest setting, at one loop and for one background.

In the matrix-model description, a black hole is a thermal state of a bound state of the branes described by the matrices, as for the D0-branes in the BFSS model. The simplest compact noncommutative background is the fuzzy sphere: with the Myers term the three matrices $A^{1,2,3}$ do not describe $N$ points but a two-dimensional surface, in analogy with the Myers effect, in which D0-branes blow up into a D2-brane~\cite{myers,madore}; in the IKKT model the D-instantons polarize into a spherical Euclidean D1-brane~\cite{hl1,kmpvz1}. The IKKT action has no classical fuzzy-sphere solution, and the cubic Myers term has to be added by hand (Sec.~\ref{sec:model}), as in the polarized IKKT model, where it is accompanied by supersymmetric mass terms~\cite{bonelli,hl1}. Adding a Myers term preserves the convergence of the Yang--Mills matrix integrals, and a supersymmetric Myers term leaves the partition function of the IIB matrix model invariant~\cite{aw}.

Quantum corrections to fuzzy spheres and other fuzzy homogeneous spaces have been studied in the IIB matrix model, with and without the Myers term, up to two loops~\cite{itkt,ikttho,it,kkt1,kkt2,kkm}. The stability of the fuzzy sphere has been studied nonperturbatively in Yang--Mills--Chern--Simons matrix models: in the bosonic model it decays to a Yang--Mills phase below a critical Chern--Simons coupling, in the supersymmetric four-dimensional one it is stable~\cite{abnn,aann}.
Thermodynamics of fuzzy spheres has been studied in the plane-wave matrix model, where the fuzzy sphere is a classical vacuum: the one-loop free energy around it was obtained for arbitrary $N$ in the limit of large mass, with the result that the trivial vacuum dominates at low temperature and the fuzzy sphere at sufficiently high temperature~\cite{sy}. The degeneracy of the classical vacua of that model at zero temperature is lifted at finite temperature~\cite{kny}, and its finite-temperature effective actions have been evaluated up to two loops~\cite{km}. The plane-wave matrix model is a supersymmetric quantum mechanics with a mass deformation, whereas here the thermal circle is imposed on the zero-dimensional IKKT model.

The near-extremal D0 and D2 black holes, our reference below, have a positive heat capacity and an entropy that vanishes as a power of the temperature at $T\to0$ (Sec.~\ref{sec:bh}). In previous work~\cite{prev} we computed the one-loop effective action of the IKKT model with the Myers term around this fuzzy $S^2$ and found a heat capacity that is negative at low and at high temperature, no intrinsic Hawking temperature, and a power of $N$ in the entropy that depends on what is held fixed as $N\to\infty$. A negative heat capacity is natural for a Schwarzschild black hole~\cite{bekenstein,hawking} but not for these; together with the other two points it is in tension with the black-hole interpretation, to be understood rather than a refutation of it.

At high temperature the heat capacity of that model is negative because of the zero-point term, which mass terms modify. Mass terms can be generated by a mechanism of the same kind as the one that defines the temperature, antiperiodic fermions, here along compactified spatial directions (Scherk--Schwarz~\cite{scherk_schwarz}): compactifying six spatial directions on a torus with antiperiodic fermions generates at one loop mass terms for the zero modes of the IKKT matrices, which break $SO(10)$ to $SO(4)\times SO(6)$~\cite{Laliberte:2024}. These masses differ from those of the polarized IKKT model, which are positive, preserve $SO(3)\times SO(7)$ and are accompanied by a fermion mass: here they are negative in the Euclidean convention and there is no fermion mass. A variant of this mechanism has been used to construct a fuzzy-sphere black hole in the BFSS model at zero temperature~\cite{lw}, following the proposal of Ref.~\cite{chu}; its relation to the present work is discussed in Sec.~\ref{sec:disc}. The generated masses do not replace the cubic Myers term, which remains an input (Sec.~\ref{sec:disc}). This raises the question addressed here: do mass terms of this type change the thermodynamics of the fuzzy sphere in the IKKT model, and with it the comparison with black holes?

We answer it at one loop, in the $SU(N)$ sector, for two models: Model~W, the model of~\cite{prev} (Myers term only), and Model~A, which has in addition constant mass terms with the pattern generated by the compactification and a free coefficient, independent of the temperature (Sec.~\ref{sec:model}). Model~A is an effective model: its fermions are those of Model~W. We study the thermodynamics of one background, a saddle point of the finite-temperature matrix integral, and not the full partition function; whether the sphere dominates over other backgrounds is addressed only in part (Sec.~\ref{sec:dom}).

The gravity duals known for the fuzzy-sphere vacua of the polarized IKKT model are smooth and have no horizon, and the irreducible sphere, which is our background, lies outside the regime of validity of supergravity~\cite{kmpvz1}. By analogy with the BFSS picture we take the near-extremal D0 and D2 branes as the reference black holes; this is an analogy of pictures and not an identification, and the map between the temperatures of the two sides is not known (Sec.~\ref{sec:bh}). We therefore do not compare the coefficient of the entropy with that of the black holes, which requires this map and also the normalization of the entropy. We compare quantities that are independent of them: the sign structure of the heat capacity, the $N$-scaling, and the logarithmic slope $d\ln S/d\ln T$, for which only the exponent of the temperature map is assumed (Sec.~\ref{sec:bh}).

In Model~W the one-loop free energy, entropy and heat capacity are obtained in closed form in the scaling regime, for the heat capacity including the terms of order $N^0$; the heat capacity is positive in a window between two temperatures that scale differently with $N$, and negative below and above it (Secs.~\ref{sec:oneloop}, \ref{sec:thermo}). In Model~A the low-temperature and the leading scaling terms are those of Model~W with a shifted radius, and the high-temperature signs of the $T$-dependent entropy, the energy and the heat capacity change only above a critical value of the mass (Sec.~\ref{sec:mass}). We then ask whether the sphere dominates over the reducible backgrounds: at the classical radius it has the lower action wherever the competing sector of equal blocks has a stationary point at one loop, but we do not establish dominance over all stationary points; with the mass terms the reducible sectors are classically unstable in the relative positions of the blocks (Sec.~\ref{sec:dom}). Finally we compare the absolute entropy with that of the D0 and D2 black holes (Sec.~\ref{sec:bh}): to first order their logarithmic slopes are not reached below a threshold of the loop-expansion parameter, above which the one-loop saddle point ceases to exist at low temperature; above the threshold the slope diverges at the temperature at which the saddle point ceases to exist and, if the entropy stays positive, passes through them at higher temperature, where the parameter is not small; the mass terms increase the loop-expansion parameter that is required.

We regard the results as not inconsistent with the D0 and D2 thermodynamics in a narrow window, conditional on the assumptions made explicit in Sec.~\ref{sec:bh}, and not as a reproduction of black-hole thermodynamics.

The paper is organized as follows. Sec.~\ref{sec:model} defines the models, the mass terms and the fuzzy-sphere background; Sec.~\ref{sec:oneloop} gives the one-loop effective action; Sec.~\ref{sec:thermo} the thermodynamics without mass terms (Model~W); Sec.~\ref{sec:mass} the effects of the mass terms; Sec.~\ref{sec:dom} the comparison with the reducible backgrounds, including the relation to the Yang--Mills--Chern--Simons matrix model; Sec.~\ref{sec:bh} the comparison with D0 and D2 black holes; Sec.~\ref{sec:disc} discusses the limitations, the relations to Ref.~\cite{lw} and to the polarized IKKT model, and the outlook. Technical details are in Appendices~A--E.

\section{Models and Fuzzy-Sphere Background}
\label{sec:model}

We follow the finite-temperature construction of Ref.~\cite{Laliberte:2023} in the conventions of our previous work~\cite{prev}. The Euclidean IKKT action~\cite{ikkt} is
\begin{equation}
I_B+I_F=-\frac1{4g^2}\Tr[A_\mu,A_\nu]^2-\frac1{2g^2}\Tr\bigl(\bar\psi\,\Gamma^\mu[A_\mu,\psi]\bigr),
\label{eq:ikkt}
\end{equation}
with $\mu,\nu=0,\dots,9$, $N\times N$ Hermitian matrices $A_\mu$, and a Weyl matrix $\psi$ ($\Gamma_{11}\psi=\psi$, $\bar\psi=\psi^{T}C$; no reality condition, the fermion integral gives a Pfaffian). The Euclidean time direction is compactified on a circle of circumference $\beta=T^{-1}$ by the translation operator $U=\mathbf 1_N\otimes e^{-2\pi\ii q}e^{-\ii p}$, $[q,p]=\ii$, with
\begin{equation}
U^{-1}A_0U=A_0+\beta,\qquad U^{-1}A_iU=A_i\ (i=1,\dots,9),\qquad U^{-1}\psi U=-\psi .
\end{equation}
The solution is
\begin{equation}
A_0=\beta q\otimes\mathbf 1_N+\sum_{n\in\mathbb Z}A_0^n\otimes e^{\ii np},\quad
A_i=\sum_{n\in\mathbb Z}A_i^n\otimes e^{\ii np},\quad
\psi=\sum_{r\in\mathbb Z+\frac12}\psi^r\otimes e^{\ii rp},
\label{eq:modes}
\end{equation}
with $\Tr=\Tr_N\otimes\Tr_{\mathcal H}$ and $\Tr_{\mathcal H}e^{\ii(n+m)p}=V\delta_{n+m,0}$, $V=\int dq$ independent of $N$. Bosonic and fermionic modes have the Matsubara frequencies $\beta n$ and $\beta r$, and the antiperiodic fermions have no zero mode. Unlike in matrix quantum mechanics, where the Matsubara frequencies are multiples of $2\pi/\beta$, here they are multiples of $\beta$: they are the differences between the eigenvalues of $A_0$ on different mirror images. A mode of frequency $\omega$ accordingly enters the free energy through $e^{-2\pi\omega/\beta}=e^{-2\pi\omega T}$.

\textbf{Mass terms from compactification.} In Ref.~\cite{Laliberte:2024} six directions $a=4,\dots,9$ of the Euclidean action \eqref{eq:ikkt} are compactified on a torus of radius $L$ by the method of mirror images~\cite{taylor}, with commuting translation operators under which the fermions are antiperiodic~\cite{scherk_schwarz}, so that the solution has the form \eqref{eq:modes} with the plane waves of the torus. The bosonic and fermionic modes carry the lattice momenta $k\in P\,\mathbb Z^6$ and $k\in P(\mathbb Z+\tfrac12)^6$, $P=2\pi L$, and the antiperiodic fermions have no zero mode. For $L\gg g_{\rm eff}^{1/2}$, where $g_{\rm eff}$ is the coupling of the resulting six-dimensional Yang--Mills theory, the non-zero modes are integrated out in perturbation theory, and at the first non-trivial order the zero modes have the action
\begin{equation}
I_{\rm eff}=I_B\big|_{g\to g_{\rm eff}}+\frac12\sum_{\mu}m_\mu^2\,\Tr_N A_\mu^2 ,
\end{equation}
where $I_B$ is the bosonic part of \eqref{eq:ikkt} for the zero modes (traces over $N\times N$ matrices, as in Ref.~\cite{Laliberte:2024}), the sum runs over all ten directions, and in the Euclidean convention used below, Eq.~\eqref{eq:Imass}, the coefficients are negative,
\begin{equation}
m_\mu^2=-16\,N\,D\times\{1\ (\mu=0,\dots,3),\ \tfrac23\ (\mu=a)\},\qquad D=\frac{\pi}{2P^2}=\frac1{8\pi L^2},
\label{eq:masses}
\end{equation}
with the sum rule $\sum_\mu m_\mu^2=-128\,ND$. Here $D$ is the difference of the fermionic and bosonic lattice sums $\sum k^{-2}$ (Appendix~\ref{app:masses}); each sum diverges and the difference is finite. It vanishes for periodic fermions, where supersymmetry is restored. The masses break $SO(10)$ to $SO(4)\times SO(6)$; Ref.~\cite{Laliberte:2024} states that they also break the gauge invariance $\delta A_\mu=\ii[A_\mu,\alpha]$, and the consequences for the mass terms used here are discussed below.\footnote{$N$ is the size of the matrices, denoted $M$ in Ref.~\cite{Laliberte:2024}.}

\textbf{Models W and A.} The action \eqref{eq:ikkt} has no fuzzy-sphere solution~\cite{prev}. The relation to the polarized IKKT model~\cite{bonelli,hl1}, which contains the Myers term together with supersymmetric mass terms, is discussed in Sec.~\ref{sec:disc}. As in~\cite{prev}, we add by hand the cubic Myers term~\cite{myers}, with real coupling $\kappa$ and $i,j,k=1,2,3$,
\begin{equation}
I_{\rm Myers}=\frac{\ii\kappa}{3g^2}\,\epsilon_{ijk}\Tr\bigl([A^i,A^j]A^k\bigr).
\end{equation}
We take $\kappa>0$, which can always be arranged by a rotation reversing $A_1$, $A_2$, $A_3$ and $A_4$.
Model~W is the model of~\cite{prev}: the action \eqref{eq:ikkt} with the Myers term only ($\mu^2=\mu_m^2=0$). Model~A has in addition constant mass terms for the Matsubara modes of \eqref{eq:modes}, with the pattern \eqref{eq:masses}: a mass $\mu^2\equiv\mu_i^2$ for the three sphere directions and masses $\mu_m^2$ for the seven transverse directions $m=0,4,\dots,9$, the thermal direction and the six torus directions $a=4,\dots,9$, with $\mu_a^2=\tfrac23\mu^2$ and $\mu_0^2=0$,
\begin{equation}
I_{\rm mass}=\frac V{2g^2}\sum_{n\in\mathbb Z}\Bigl[\mu^2\sum_{i=1}^3\Tr_N\bigl(A_i^{-n}A_i^{\,n}\bigr)+\sum_m\mu_m^2\,\Tr_N\bigl(A_m^{-n}A_m^{\,n}\bigr)\Bigr],\qquad u\equiv\frac V{g^2}.
\label{eq:Imass}
\end{equation}
Here $u\mu_i^2=m_i^2$ and $u\mu_a^2=m_a^2$, with $m_i^2$ and $m_a^2$ of Eq.~\eqref{eq:masses}, which are independent of $V$, $g$ and $T$; hence Eq.~\eqref{eq:Imass} carries no factor $V$ (Appendix~\ref{app:masses}). In Model~A the overall size of the masses is a free parameter. The mass terms act on $A_i^n$, $i=1,2,3$ (including the sphere background in $A_i^0$), and on the modes of the six torus directions of the $SU(N)$ sector. With $\mathrm{STr}\,M^2$ the sum of the squared masses over the ten directions,
\begin{equation}
\mathrm{STr}\,M^2\equiv3\mu^2+\sum_m\mu_m^2=7\mu^2,
\label{eq:STr}
\end{equation}
where $\mu^2<0$ is the free parameter of the model.

The masses of the sphere directions are compatible with gauge invariance: the term for the sphere directions is the conjugation-invariant $\Tr A_iA_i$ of the full matrices, so that the $J=l$ modes, which are the gauge orbit of the background, remain zero modes of the gauge-invariant quadratic form at the stationary radius (their eigenvalue in Eq.~\eqref{eq:omega} is that of the gauge-fixing term); the modes of the torus directions at vanishing torus momentum are not shifted by the gauge transformations.

For the thermal direction we set $\mu_0^2=0$. A mass for the Matsubara modes $a_0^n$ ($n\neq0$) is not invariant under $\delta a_0^n=\beta n\,\theta^n$: the one-loop self-energy of $a_0^n$ ($n\neq0$) from the non-zero torus modes is transverse, $q_M\Pi_{MN}(q)=0$ for $q=\beta n\,e_0$, so that $\Pi_{00}=0$ (Appendix~\ref{app:masses}), and with $\mu_0^2\neq0$ the one-loop free energy at the saddle point would depend on the gauge parameter (Appendix~\ref{app:shift}). For the zero mode $a_0^0$ (the Wilson line) the torus pattern would give a mass; this is not included in the model, a choice that only removes a $T$-independent term of order $\ln N$ in $S$ (Appendix~\ref{app:masses}). The thermal circle is not part of the lattice: its modes are summed explicitly in $W^{(1)}$ (Sec.~\ref{sec:oneloop}), and counting them in the mass would count them twice.

In Model~A the fermions are those of Model~W: antiperiodic in the thermal direction, they keep their Matsubara tower and receive no mass. In a compactification, massless fermion zero modes on the torus would require periodic fermions, for which $D=0$, whereas the antiperiodic fermions that generate the masses have no zero mode. Model~A is therefore an effective model, in which mass terms of the generated form are added to Model~W, and not a consequence of a compactification of the thermal model. Both models are formulated in the $SU(N)$ sector: the trace parts of $A_\mu$ decouple from the classical action of Model~W (the action is invariant under $A_\mu\to A_\mu+c_\mu\mathbf 1$), and in Model~A the mass terms are restricted to the traceless modes; the effect of the $U(1)$ sector on the thermodynamics is stated in Sec.~\ref{sec:thermo}.

\textbf{Fuzzy sphere.} The fuzzy-sphere~\cite{madore} background is
\begin{equation}
B_0=\beta q\otimes\mathbf 1_N,\qquad B_i=\alpha L_i\otimes 1\ (i=1,2,3),\qquad B_i=0\ (i=4,\dots,9),\qquad\chi=0,
\label{eq:background}
\end{equation}
with the spin-$j$ ($j=(N-1)/2$) generators $[L_i,L_j]=\ii\epsilon_{ijk}L_k$, $L_iL_i=j(j+1)\mathbf 1_N$. The classical action is
\begin{equation}
I^{(0)}(\alpha)=\frac{V\,j(j+1)N}{g^2}\Bigl[\frac{\alpha^4}{2}-\frac{2\kappa}{3}\alpha^3+\frac{\mu^2}{2}\alpha^2\Bigr],\qquad\mu^2\equiv\mu_i^2\ (i=1,2,3),
\label{eq:Icl}
\end{equation}
stationary at $\alpha(2\alpha^2-2\kappa\alpha+\mu^2)=0$. In Model~W ($\mu^2=0$) the radius is fixed to $\alpha=\kappa$, independently of $N$, with
\begin{equation}
I^{(0)}\big|_{\alpha=\kappa}=-\frac{V\kappa^4j(j+1)N}{6g^2}=-\frac{u\,\kappa^4N(N^2-1)}{24},
\end{equation}
independent of $T$, so that $E_{\rm cl}=0$ and $S_{\rm cl}=u\kappa^4N(N^2-1)/24$. In Model~A, $\mu^2<0$ and the stationary radius is
\begin{equation}
\alpha_+=\tfrac12\bigl(\kappa+\sqrt{\kappa^2-2\mu^2}\bigr)=\kappa\,\frac{1+\sqrt{1+\eta}}2,\qquad\eta\equiv-\frac{2\mu^2}{\kappa^2}>0 .
\label{eq:alphaplus}
\end{equation}
Writing $f(\alpha)$ for the bracket in \eqref{eq:Icl}, the quartic $f$ has a local maximum at $\alpha=0$ and minima at $\alpha_-<0<\alpha_+$, where $\alpha_-=\tfrac12\bigl(\kappa-\sqrt{\kappa^2-2\mu^2}\bigr)$. Since $f(\alpha)-f(-\alpha)=-4\kappa\alpha^3/3<0$ for $\alpha>0$, $\alpha_+$ is the absolute minimum. The background \eqref{eq:background} is invariant under $SO(3)$ (combined with gauge transformations) and $SO(6)$, so that stationarity in $\alpha$ implies stationarity of the classical action in all directions of field space.

\section{One-Loop Effective Action}
\label{sec:oneloop}

We split $A_\mu=B_\mu+a_\mu$, $\psi=\chi+\varphi$ about the background \eqref{eq:background}, fix the gauge in the background-field Lorenz gauge~\cite{abbott} ($\xi=1$) with Faddeev--Popov ghosts~\cite{fp} $b,c$, and integrate over the fluctuations at quadratic order (Appendix~\ref{app:bgexpansion}). This gives the effective action $W=\beta F$,
\begin{equation}
W=I^{(0)}(\alpha)+W^{(1)}+\cdots,
\end{equation}
with $I^{(0)}$ of \eqref{eq:Icl}. The fluctuations are expanded in the fuzzy spherical harmonics $\hat Y_{lm}$~\cite{dsv,abnn} ($l=0,\dots,N-1$), $L^2_{\rm ad}\hat Y_{lm}=l(l+1)\hat Y_{lm}$, and in the Matsubara modes of \eqref{eq:modes}~\cite{kawahara_fuzzy}. The mode $l=0$ is the trace sector and is excluded (Secs.~\ref{sec:model} and~\ref{sec:thermo}). Since $[B_0,\cdot\,]$ acts as $-\beta n$ on $e^{\ii np}$, the mode number $n$ enters every eigenvalue only through $(\beta n)^2$.

\textbf{Spectrum.} In each sector $l\ge1$ the eigenvalues of the gauge-fixed bosonic operator are $(\beta n)^2+\omega^2$, and those of the squared fermionic operator are $(\beta r)^2+\Omega^2$, $r\in\mathbb Z+\tfrac12$. The three sphere directions are coupled by the Myers cross term: on the modes $a_i^n$ the operator is $(\beta n)^2\delta_{ij}+\Delta_{ij}$, with
\begin{equation}
\Delta_{ij}=\bigl[\alpha^2L^2_{\rm ad}+\mu^2\bigr]\delta_{ij}+2\ii\alpha(\alpha-\kappa)\,\epsilon_{ijk}\mathrm{ad}L_k ,
\end{equation}
and are classified by the total spin $J=l+1,\,l,\,l-1$ (multiplicity $2J+1$): the second term is $\nu\,\mathbf S\!\cdot\!\boldsymbol\Lambda$ with $\Lambda_i=\mathrm{ad}\,L_i$, $\nu=2\alpha(\kappa-\alpha)$, $(S_k)_{ij}=-\ii\epsilon_{kij}$, and $\mathbf S\!\cdot\!\boldsymbol\Lambda=l,\,-1,\,-(l+1)$ for $J=l+1,\,l,\,l-1$. Using the stationarity condition $\mu^2=\nu$ the eigenvalues are
\begin{equation}
\begin{aligned}
\omega_{l,l+1}^2&=(l+1)(\alpha^2l+\mu^2), &\omega_{l,l}^2&=\alpha^2l(l+1), &\omega_{l,l-1}^2&=l\bigl(\alpha^2(l+1)-\mu^2\bigr),\\
\omega_{l,m}^2&=\alpha^2l(l+1)+\mu_m^2 && &&(m=0,4,\dots,9;\ \text{multiplicity }2l+1),
\end{aligned}
\label{eq:omega}
\end{equation}
where the seven transverse directions are the thermal one and $a=4,\dots,9$. The $J=l$ modes are the gauge-orbit modes; the ghosts have $\omega_{l,l}$ with multiplicity $-2(2l+1)$ in units of one real boson. The fermions are massless in both models: on the 16-component chiral space, $\mathbf{16}=\mathbf 2\otimes\mathbf 8$ under $SO(3)\times SO(6)$, the squared Dirac operator is $(\beta r)^2+\alpha^2(\sum_i\Lambda_i^2-\boldsymbol\sigma\!\cdot\!\boldsymbol\Lambda)$ where the Pauli matrices $\boldsymbol\sigma$ act on the $\mathbf 2$. Since $\boldsymbol\sigma\!\cdot\!\boldsymbol\Lambda=l,\,-(l+1)$ for $j=l\pm\tfrac12$,
\begin{equation}
\Omega^{(+)}_l=\alpha\,l\ \ (\text{degeneracy }16(l+1)),\qquad\Omega^{(-)}_l=\alpha(l+1)\ \ (\text{degeneracy }16\,l).
\label{eq:Omega}
\end{equation}
In Model~W ($\mu^2=\mu_m^2=0$, $\alpha=\kappa$) all bosonic frequencies equal $\kappa\sqrt{l(l+1)}$ and the spectrum is that of~\cite{prev}. In Model~A all frequencies are real for $\eta<8$, which we assume. The most restrictive condition is $\alpha^2+\mu^2>0$, from $J=l+1$ at $l=1$; it implies $2\alpha^2+\mu_m^2\ge\alpha^2+(\alpha^2+\mu^2)>0$, and the remaining eigenvalues are positive for $\mu^2<0$.

\textbf{One-loop free energy.} With $x=2\pi\omega/\beta=2\pi\omega T$, one has, up to $\omega$-independent constants,
\begin{equation}
\sum_{n\in\mathbb Z}\ln\bigl[(\beta n)^2+\omega^2\bigr]=x+2\ln\bigl(1-e^{-x}\bigr),\qquad
\sum_{r\in\mathbb Z+\frac12}\ln\bigl[(\beta r)^2+\omega^2\bigr]=x+2\ln\bigl(1+e^{-x}\bigr)
\end{equation}
(Appendix~\ref{app:bgexpansion}), and the factor $V/g^2$ drops out. Since $\mu_0^2=0$, $\omega_{l,0}=\omega_{l,l}$, and the $J=l$ sphere mode and the thermal mode cancel the two ghosts. Eight physical bosonic modes remain, two from the sphere directions and six from the directions $a=4,\dots,9$, with $\omega_{l,a}^2=\alpha^2l(l+1)+\mu_a^2$, against eight fermionic ones:
\begin{equation}
W^{(1)}=W_{\rm ZPE}+W_{\rm th},\qquad W_{\rm ZPE}=\frac{2\pi}\beta\sum_{l=1}^{N-1}Z(l),
\label{eq:W1}
\end{equation}
\begin{equation}
Z(l)=\frac{2l+3}2\,\omega_{l,l+1}+\frac{2l-1}2\,\omega_{l,l-1}+3(2l+1)\,\omega_{l,a}-8\alpha\,l(l+1),
\label{eq:Zl}
\end{equation}
\begin{multline}
W_{\rm th}=\sum_{l=1}^{N-1}\Bigl\{\sum_{J=l\pm1}(2J+1)\ln\bigl(1-e^{-x_{l,J}}\bigr)+6(2l+1)\ln\bigl(1-e^{-x_{l,a}}\bigr)\\
-8(l+1)\ln\bigl(1+e^{-x^{(+)}_l}\bigr)-8\,l\ln\bigl(1+e^{-x^{(-)}_l}\bigr)\Bigr\},
\label{eq:Wth}
\end{multline}
where $x_{l,J}$, $x_{l,a}$ and $x^{(\pm)}_l$ are $x$ for $\omega_{l,J}$, $\omega_{l,a}$ and $\Omega^{(\pm)}_l$. For Model~W this is $W_{\rm ZPE}=\tfrac{8\pi}\beta\sum_lC(l)$, $W_{\rm th}=8\sum_lT(l)$ of~\cite{prev}.

The terms of order $l^2$ and $l$ in $Z(l)$ cancel for any masses (the former as $8-8=0$, the latter as shown in Appendix~\ref{app:bgexpansion}), and
\begin{equation}
Z(l)\xrightarrow{l\to\infty}Z_\infty=\alpha\Bigl[1+\frac{3\mu^2+\sum_m\mu_m^2}{2\alpha^2}-\frac{\mu^4}{4\alpha^4}\Bigr],\qquad
W_{\rm ZPE}=\frac{2\pi}\beta\bigl[N Z_\infty+O(1)\bigr],
\label{eq:Zinf}
\end{equation}
with $Z(l)-Z_\infty=O(l^{-2})$ (Appendix~\ref{app:bgexpansion}). The masses enter through the supertrace $\mathrm{STr}M^2=3\mu^2+\sum_m\mu_m^2$ and through the splitting term $-\mu^4/4\alpha^4$. In Model~W, $Z_\infty=\kappa>0$: the zero-point term is positive and linear in $N$, as in~\cite{prev}.

\textbf{Order of the expansion.} We evaluate $W^{(1)}$ at the classical radius. The shift of the saddle point induced by $W^{(1)}$ is of order $u^{-1}$ and changes $W$ at the order of the two-loop term, which we do not compute. The shift is kept only in the test of the absolute entropy and in the existence of the saddle point (Secs.~\ref{sec:dom} and~\ref{sec:bh}). It is computed in the gauge $\xi=1$ of this section; its gauge dependence is subleading in $N$ (Appendix~\ref{app:shift}).

\section{Thermodynamics without Mass Terms}
\label{sec:thermo}

We define $W=\beta F$, $E=-T^2\partial_TW$, $S=-\partial_T(TW)$ and $C_V=\partial_TE=T\partial_TS$, at fixed $V$ and $g$ and in the $SU(N)$ sector ($l=1,\dots,N-1$). The classical action \eqref{eq:Icl} does not depend on $T$, so that $E_{\rm cl}=0$, $S_{\rm cl}=-I^{(0)}$, and the temperature dependence of $E$, $S$, $C_V$ comes from $W^{(1)}$, Eqs.~\eqref{eq:W1}--\eqref{eq:Wth}. The trace sector ($l=0$) is treated at the end of this section; in this section $S$ denotes the one-loop part of the entropy.

The statements of this section are those of Model~W. In Model~A the leading terms in regimes~I and~II of Table~\ref{tab:regimes} are the same functions, with $y$ replaced by $Y=2\pi\alpha_+NT$; the terms of order $N^0$ and the zero-point terms (regimes~III and~IV) differ, and the high-temperature signs of $S$, $E$, $C_V$ can change (Sec.~\ref{sec:mass}).

\textbf{Scaling regime.} Let $\tau\equiv2\pi\kappa T$ and $y\equiv N\tau=2\pi\kappa NT$, and take $N$ large at fixed $y$. The sum in Eq.~\eqref{eq:Wth} is dominated by $l=O(N)$, where all modes have $x\simeq\tau(l+\tfrac12)$, so that
\begin{equation}
W_{\rm th}\simeq8\sum_l(2l+1)\ln\tanh\frac x2\simeq\frac{16}{\tau^2}\int_0^yx\ln\tanh\frac x2\,dx ,
\label{eq:Wscal}
\end{equation}
while $W_{\rm ZPE}$ is only of order $N$. The thermodynamic quantities follow by differentiation; with the subleading terms from the Euler--Maclaurin formula (Appendix~\ref{app:scaling}) one finds
\begin{equation}
\begin{aligned}
C_V&=N^2\Phi(y)+\rho_{{\rm tot},W}(y)+O(N^{-2}),\qquad S=N^2s(y)-\frac{16}3\ln N+O(1),\\
E&=-\frac{N}{2\pi\kappa}\,\frac{16J(y)}{y}+O(N^{-1}),
\end{aligned}
\label{eq:scaling}
\end{equation}
with
\begin{equation}
\Phi(y)=-\frac{16\,y}{\sinh y}+\frac{16J(y)}{y^2},\qquad s(y)=-8\ln\tanh\frac y2-\frac{8J(y)}{y^2},\qquad J(y)=\int_0^y\frac{x^2}{\sinh x}\,dx ,
\label{eq:Phi}
\end{equation}
and $s'(y)=\Phi(y)/y$. The limits are $\Phi\to-8$ for $y\to0$ and $\Phi\to56\zeta(3)/y^2$ for $y\to\infty$ (using $J(\infty)=\tfrac72\zeta(3)$). The correction $\rho_{{\rm tot},W}(y)$, Eq.~\eqref{eq:rhoW}, is of order $N^0$ and contains the zero-point contribution $-2y$: $\rho_{{\rm tot},W}\to8$ for $y\to0$, $\rho_{{\rm tot},W}\to\tfrac{16}3-2y$ for $y\to\infty$ (Appendix~\ref{app:scaling}).
The summand of $C_V$ (zero-point and thermal parts together) is an even analytic function of the frequency, so that in this regime only even powers of $1/N$ appear in $C_V$.

\textbf{Limiting regimes.} Table~\ref{tab:regimes} gives the leading terms in four regimes of the exact sums; regime~II is the scaling regime above. In regime~I, $E=-8(N^2-1)\,T\bigl[1-\tfrac{y^2}{12}+O(y^4)\bigr]$. In regime~IV, $E=-2\pi\kappa NT^2$, and the thermal corrections are of order $e^{-2\pi\kappa T}$.
\begin{table}[h]
\centering\small
\renewcommand{\arraystretch}{1.6}
\begin{tabular}{@{}l p{3.0cm} p{4.6cm} p{6.0cm}@{}}
 & range & $C_V$ & $S$ \\ \hline
I & $y<\pi$ & $-8(N^2-1)\bigl[1-\tfrac{y^2}4+O(y^4)\bigr]$ & $-8(N^2-1)\bigl[\ln(\pi\kappa T)+1-\tfrac{y^2}8+O(y^4)\bigr]-4\Lambda(N)$ \\
II & $y$ fixed, $N\to\infty$ & $N^2\Phi(y)$ & $N^2s(y)-\tfrac{16}3\ln N$ \\
III & $\tau\ll1$, $y\gg2\ln N$ & $\dfrac{56\zeta(3)}{\tau^2}-2N\tau+\dfrac{16}3+O(\tau^2)$ & $-\dfrac{28\zeta(3)}{\tau^2}-2N\tau+\dfrac{16}3\ln\tau+O(1)$ \\
IV & $\tau\gtrsim1$ & $-4\pi\kappa NT$ & $-4\pi\kappa NT$ \\
\end{tabular}
\caption{Leading terms of $C_V$ and $S$ (Model~W); $\Lambda(N)=\sum_{l=1}^{N-1}(2l+1)\ln[l(l+1)]$. In regime~IV, $N$ stands for $N+O(1)$.}
\label{tab:regimes}
\end{table}

\textbf{Sign structure of $C_V$.} $\Phi$ has exactly one zero $y_1$, defined by $\Phi(y_1)=0$ (Appendix~\ref{app:scaling}), with $\Phi<0$ for $y<y_1$ and $\Phi>0$ for $y>y_1$. At large $y$ the zero-point term $-2y$ overtakes the thermal term $56\zeta(3)N^2/y^2$, which gives a second zero
\begin{equation}
y_2=\bigl(28\zeta(3)N^2\bigr)^{1/3}+\frac89+O(N^{-2/3}).
\end{equation}
Hence $C_V<0$ for $y<y_1$, $C_V>0$ for $y_1<y<y_2$ and $C_V<0$ for $y>y_2$: the sign structure is $(-,+,-)$, the low-temperature part being the logarithmic term $-8(N^2-1)$ and the high-temperature part the zero-point term. The ratio $y_2/y_1$ grows as $N^{2/3}$, so the positive window widens with $N$; in terms of the temperature, $\kappa T_2\propto N^{-1/3}$.

\textbf{Order of the entropy.} In the scaling regime, $S=O(N^2)$ at fixed $y$, whereas the classical term $S_{\rm cl}=u\kappa^4N(N^2-1)/24$ is $O(N^3)$ at fixed $u\kappa^4$. The loop expansion is controlled by $\varepsilon\equiv1/(u\kappa^4N)$; since $S_{\rm cl}\simeq N^2/(24\varepsilon)$, the classical and one-loop terms are of the same order at fixed $\varepsilon$, as in the scaling used for the fuzzy sphere in matrix quantum mechanics~\cite{kawahara_fuzzy}; the comparison of the two terms is made in Sec.~\ref{sec:bh}.

Finally, the trace sector ($l=0$), which is not included above, decouples by the shift symmetry of Sec.~\ref{sec:model}; its one-loop action is $W_{U(1)}=a_U\ln\beta+b_U\ln V+\text{const}$, with $a_U=-8$ from the non-zero Matsubara modes ($-9$ if the holonomy is integrated over its period) and $b_U$ depending on the measure. It adds the constant $a_U$ to $C_V$, so that only the terms of order $N^0$ change, for example $-8(N^2-1)\to-8N^2$ at low temperature, and the sign structure of $C_V$ is unchanged at large $N$.

\textbf{Dual quantum mechanics.} The frequencies $\beta n$ are the Matsubara frequencies $2\pi n/\beta_M$ of a matrix quantum mechanics on a circle of circumference $\beta_M=2\pi/\beta$, to which the compactified model is T-dual~\cite{Laliberte:2023}. With $V/g^2=\beta_M/g_M^2$, and with $g_M$ and $\mu^2$ held fixed in place of $V/g^2$ and $u\mu^2$, Eqs.~\eqref{eq:W1} and~\eqref{eq:Wth} are the one-loop terms of an ordinary thermal ensemble at temperature $T_M=1/\beta_M$. The entropy and heat capacity of that ensemble, $S_M=(\beta_M\partial_{\beta_M}-1)W$ and $C_M=-\beta_M\partial_{\beta_M}S_M$, do not receive a classical contribution, and at the classical radius they are those of free oscillators of frequencies $\omega$,
\begin{equation}
S_M=\sum_\omega\Bigl[\frac{x}{e^x\mp1}\mp\ln\bigl(1\mp e^{-x}\bigr)\Bigr],\qquad C_M=\sum_\omega\frac{x^2e^x}{(e^x\mp1)^2},\qquad x=\beta_M\omega,
\label{eq:dualSC}
\end{equation}
with the upper (lower) signs for bosons (fermions) and the sum over the physical modes with their multiplicities. Both are positive for every $N$, $T_M$ and $0\le\eta<8$ (in the $SU(N)$ sector). Since $T=\beta_M/2\pi$, the two heat capacities are related by
\begin{equation}
C_V=C_M-2\beta_M E_1,\qquad E_1=\partial_{\beta_M}W^{(1)},
\label{eq:CVCM}
\end{equation}
so that the negative values of $C_V$ come from the second term. In the scaling regime, with $Y=\alpha_+N\beta_M$ ($\alpha_+=\kappa$ in Model~W),
\begin{equation}
S_M=N^2\Bigl[8\ln\coth\frac Y2+\frac{24J(Y)}{Y^2}\Bigr],\qquad C_M=N^2\Bigl[\frac{48J(Y)}{Y^2}-\frac{16Y}{\sinh Y}\Bigr]
\label{eq:dualscaling}
\end{equation}
at order $N^2$. Here $2S_M-C_M=16N^2\bigl[\ln\coth(Y/2)+Y/\sinh Y\bigr]>0$, hence $0<d\ln S_M/d\ln T_M<2$. For $Y\to0$ the ratio $C_M/S_M$ tends to $0$, and for $Y\to\infty$, $S_M\to84\zeta(3)N^2/Y^2$ and $C_M\to2S_M$, the behavior of free massless fields on a two-sphere.

\section{Effects of the Mass Terms}
\label{sec:mass}

The mass terms leave the leading low-temperature and scaling behavior unchanged, with $y\to Y$, modify the terms of order $N^0$, and reverse the high-temperature signs for $\eta$ above a critical value $\eta_0$. In Model~A, $\eta=-2\mu^2/\kappa^2$ of Sec.~\ref{sec:model} is the only parameter beyond those of Model~W, and the results of this section hold for any $0<\eta<8$. The radius and the masses are $\alpha\equiv\alpha_+=\kappa r$, $r=\tfrac12(1+\sqrt{1+\eta})$, $\eta=4r(r-1)$, $\mu^2=-\eta\kappa^2/2$. For the pattern of masses \eqref{eq:masses}, Eq.~\eqref{eq:STr} gives $\mathrm{STr}\,M^2=7\mu^2=-\tfrac72\eta\kappa^2$. At the stationary radius $I^{(0)}(\alpha_+)=-\tfrac14uN(N^2-1)\,\alpha_+^3\bigl(\tfrac{\alpha_+}2-\tfrac\kappa3\bigr)$, so that
\begin{equation}
S_{\rm cl}=\frac{u\kappa^4N(N^2-1)}{24}\;r^3(3r-2),
\label{eq:Scl_A}
\end{equation}
which is the expression of Model~W at $r=1$. For orientation, the masses \eqref{eq:masses} of Ref.~\cite{Laliberte:2024} correspond to $\eta=32\,\varepsilon\,(N\kappa)^2D=16\pi\,\varepsilon\,(N\kappa/P)^2$ with $\varepsilon=1/(u\kappa^4N)$, independent of $T$; we do not use this value, because the masses of the compactification are not derived for the thermal model (Sec.~\ref{sec:model}).

\textbf{Low temperature.} For $x=2\pi\omega T\to0$ each of the $8(N^2-1)$ physical bosonic modes contributes $\ln x$ to $W^{(1)}$ and each fermionic mode a constant, whatever the frequency $\omega>0$, so that $C_V\to-8(N^2-1)$ when $x\ll1$ for all modes, i.e.\ for $Y=2\pi\alpha_+NT\ll1$ (the highest frequency is $\simeq\alpha_+N$), in both models.

\textbf{Scaling regime.} The leading terms are those of \eqref{eq:scaling} with $y$ replaced by $Y=2\pi\alpha_+NT$. At order $N^0$,
\begin{equation}
C_V=N^2\Phi(Y)+\rho_{{\rm tot},A}(Y)+O(N^{-2}),\qquad
\rho_{{\rm tot},A}=\rho_{{\rm tot},W}+\frac{\hat m^2}4\Bigl[2h_B-Y\,h_B'-4\Bigr]-\frac{\mathrm{STr}M^2}{2\alpha^2}\bigl(h_B-2\bigr),
\label{eq:rhoA}
\end{equation}
with $\hat m=\mu^2/\alpha^2$ and $h_B(x)=(x^2\coth\tfrac x2)'$, evaluated at $x=Y$ (Appendix~\ref{app:scaling}); $h_B\to2$ for $x\to0$ and $h_B\simeq2x$ for $x\to\infty$. The masses $\mu_a^2$ enter only through $\mathrm{STr}M^2$. The mass-dependent terms in $\rho_{{\rm tot},A}$ vanish as $Y\to0$, and $\rho_{{\rm tot},A}\to\tfrac{16}3-\hat m^2+\mathrm{STr}M^2/\alpha^2-2Y\,Z_\infty/\alpha$ at $Y\to\infty$, with $Z_\infty$ of \eqref{eq:Zinf}.

\textbf{High temperature.} With $\mathrm{STr}M^2=-\tfrac72\eta\kappa^2$, Eq.~\eqref{eq:Zinf} gives
\begin{equation}
\frac{Z_\infty}\alpha=1+\tfrac72\hat m-\tfrac14\hat m^2\equiv z(\eta),\qquad\hat m=\frac{\mu^2}{\alpha^2}=-\frac{2(r-1)}r .
\label{eq:zeta_eta}
\end{equation}
As $\eta$ increases from $0$ to $8$, $\hat m$ decreases monotonically from $0$ to $-1$. Since $dz/d\hat m=\tfrac72-\tfrac{\hat m}2>0$, $z$ decreases from $z(0)=1$ and has a single zero, at $\hat m_0=7-\sqrt{53}$, i.e.\ at $r_0=(9+\sqrt{53})/14$ and $\eta_0=4r_0(r_0-1)=\tfrac4{49}(2+\sqrt{53})$, with $z<0$ for $\eta_0<\eta<8$. For $2\pi\omega_{\min}T\gg1$, with $\omega_{\min}$ the lowest frequency of \eqref{eq:omega} and \eqref{eq:Omega}, $C_V=S=-4\pi T[NZ_\infty+O(1)]$ (for $S$, the $T$-dependent part), $E=-2\pi T^2[NZ_\infty+O(1)]$, so that for large $N$ the signs of $S$, $E$, $C_V$ are those of $-Z_\infty$: negative for $\eta<\eta_0$ and positive for $\eta>\eta_0$. At finite $N$ the boundary is shifted by $O(1/N)$. Therefore
\begin{equation}
\text{sign structure of }C_V:\quad(-,+,-)\ \ (\eta<\eta_0),\qquad(-,+)\ \ (\eta_0<\eta<8).
\end{equation}
For fixed $\eta<\eta_0$ and $N\to\infty$ the second zero is $Y_2=(28\zeta(3)N^2/z)^{1/3}+c_A/(6z)$ ($Y_2\ll N$ requires $z\gg1/N$) with $c_A=\tfrac{16}3-\hat m^2+\mathrm{STr}M^2/\alpha^2$ (Model~W: $z=1$, $c_A=\tfrac{16}3$). The positive window of $C_V$ exists in both cases; for $\eta>\eta_0$ it has no upper end. Table~\ref{tab:WA} compares the two models.

\begin{table}[h]
\centering\small
\renewcommand{\arraystretch}{1.4}
\begin{tabular}{@{}l p{4.6cm} p{6.4cm}@{}}
 & Model~W & Model~A \\ \hline
radius & $\alpha=\kappa$ & $\alpha_+=\kappa r$ \\
$S_{\rm cl}$ & $u\kappa^4N(N^2-1)/24$ & $\times\,r^3(3r-2)$, Eq.~\eqref{eq:Scl_A} \\
$T\to0$ & $C_V\to-8(N^2-1)$ & the same \\
scaling, $O(N^2)$ & $N^2\Phi(y)$, $y=2\pi\kappa NT$ & $N^2\Phi(Y)$, $Y=2\pi\alpha_+NT$ \\
scaling, $O(N^0)$ & $\rho_{{\rm tot},W}$ & $\rho_{{\rm tot},A}$, Eq.~\eqref{eq:rhoA} \\
$T\to\infty$ (signs of $S$, $E$, $C_V$) & $-\mathrm{sign}\,Z_\infty$, $Z_\infty=\kappa>0$ & $-\mathrm{sign}\,z(\eta)$, $z=0$ at $\eta_0$ \\
$C_V$ & $(-,+,-)$ & $(-,+,-)$ for $\eta<\eta_0$; $(-,+)$ for $\eta>\eta_0$ \\
\end{tabular}
\caption{Models~W and~A (large $N$; the mass independent of $T$; at $T\to\infty$, $S$ denotes its $T$-dependent part).}
\label{tab:WA}
\end{table}

\section{Comparison with Reducible Backgrounds}
\label{sec:dom}

Secs.~\ref{sec:thermo} and~\ref{sec:mass} give the thermodynamics of the sphere sector. Whether the sphere dominates the integral depends on the other stationary points of the classical action and on whether they exist at one loop. We treat the reducible backgrounds below; a classification of all stationary points is not attempted. We find that at the classical radius the sphere has a lower action than $k$ equal blocks wherever the latter sector has a stationary point at one loop, and that in Model~A the reducible solutions are moreover unstable in the relative positions of the blocks. This does not establish that the sphere dominates the integral. We use $\varepsilon=1/(u\kappa^4N)$, $r$, $\eta$ and $Y=2\pi\alpha_+NT=ry$ as in Secs.~\ref{sec:thermo} and~\ref{sec:mass}; Model~W is $\eta=0$, $r=1$.

\textbf{Reducible backgrounds.} For every decomposition $\sum_an_a=N$ the matrices $A_i=\alpha_+\bigl(L^{(n_1)}\oplus\dots\oplus L^{(n_k)}\bigr)$ ($i=1,2,3$), all others zero, solve the classical equations with the radius \eqref{eq:alphaplus} of the sphere: for any representation they reduce to $\alpha(2\alpha^2-2\kappa\alpha+\mu^2)L_i=0$ (Appendix~\ref{app:dom}). With $c_{\rm tot}=\sum_an_a(n_a^2-1)/4$ one finds $I^{(0)}=u\,c_{\rm tot}f(\alpha_+)$, $f(\alpha_+)=-\tfrac16\kappa^4r^3(3r-2)<0$, so that the sphere has the lowest classical action,
\begin{equation}
\Delta I^{(0)}=S_{\rm cl}\,\frac{N^3-\sum_an_a^3}{N^3-N}>0,
\label{eq:DeltaI}
\end{equation}
with $S_{\rm cl}$ of Eq.~\eqref{eq:Scl_A}. The dependence of the classical action on the representation through $\sum_an_a(n_a^2-1)$ is the same as in the polarised IKKT model, whose saddle points are likewise labelled by the $N$-dimensional representations of SU(2)~\cite{hl2,kmpvz2}.

The fluctuation operators (Appendix~\ref{app:bgexpansion}) depend on the background only through $\Lambda_k=\mathrm{ad}\,L_k$, that is, on the decomposition of $\mathrm{End}(V)=\bigoplus_{a,b}V_{n_a}\otimes V_{n_b}^*$ into spin-$l$ multiplets, which occur $m_l$ times ($l$ may be half-integer). In every multiplet the spectrum is that of Sec.~\ref{sec:oneloop}, so that
\begin{equation}
W^{(1)}_{\rm sector}=W_{l=0}+\sum_{l\ge1/2}m_l\,w(l),
\label{eq:Wsector}
\end{equation}
with $w(l)$ the summand of Eqs.~\eqref{eq:W1}--\eqref{eq:Wth}. The multiplets $l=0$ contain the trace and the moduli of the blocks (relative positions and holonomies); they are not included in the statements below (for the trace see Sec.~\ref{sec:thermo}). For $k$ equal blocks $m_l=k^2$ ($l\le N/k-1$), so that $W_{\rm red}(N;T)=k^2W_{\rm irr}(N/k;T)$ at the same radius, and with $W^{(1)}=N^2\hat w(Y)+O(\ln N)$, $\hat w(y)=16\int_0^1t\ln\tanh\frac{yt}2\,dt$, which is Eq.~\eqref{eq:Wscal} (Appendix~\ref{app:shift}),
\begin{equation}
\psi_k(Y)\equiv\frac{W_{\rm red}-W_{\rm irr}}{N^2}=\hat w(Y/k)-\hat w(Y)<0 .
\label{eq:psik}
\end{equation}
The function $-\psi_k$ decreases monotonically, from $8\ln k$ at $Y\to0$ to $28\zeta(3)(k^2-1)/Y^2$ at $Y\to\infty$ (Appendix~\ref{app:dom}). For the split $(1,N-1)$, $W_{\rm red}-W_{\rm irr}=N\varphi(Y)+O(N^0)$ up to the multiplets $l=0$, with $\varphi(Y)=-16\ln[1+1/\cosh(Y/2)]$.

\textbf{Dominance at the classical radius.} By Eqs.~\eqref{eq:DeltaI} and~\eqref{eq:psik}, at leading order in $N$ the sphere has a lower $I^{(0)}+W^{(1)}$ than $k$ equal blocks, both at the radius $\alpha_+$, if and only if
\begin{equation}
\varepsilon<\varepsilon_k(Y)\equiv\frac{r^3(3r-2)\,(1-k^{-2})}{24\,[-\psi_k(Y)]},
\label{eq:epsk}
\end{equation}
which increases with $Y$ and is smallest at $Y\to0$, $r^3(3r-2)(1-k^{-2})/(192\ln k)$. This decreases with $k$ and tends to zero as $k\to\infty$: no fixed $\varepsilon$ makes the sphere lower than all $k$-block sectors as $N\to\infty$ (at finite $N$, $k\le N$ gives a bound of order $1/\ln N$, and for $k\sim N$ the Gaussian expansion is not valid). Against $(1,N-1)$ the sphere is lower if $\varepsilon<r^3(3r-2)/\{128\ln[1+1/\cosh(Y/2)]\}$ at leading order in $N$.

\textbf{Stationary points of the one-loop action.} The comparison above uses the classical radius. At one loop a sector contributes as a saddle point only where its action has a stationary point in the radius. For the sphere, with $\sigma=\alpha/\kappa$ and $W^{(1)}=N^2\hat w(\sigma y)$, $y\hat w'(y)=16J(y)/y^2$, the stationarity of $I^{(0)}+W^{(1)}$ at fixed $\eta$ reads
\begin{equation}
\frac{\sigma^3(1-\sigma)}{2\varepsilon}+\frac{\eta\,\sigma^2}{8\varepsilon}=\frac{16J(\sigma y)}{(\sigma y)^2}.
\label{eq:exist}
\end{equation}
Solving it for $\varepsilon$ gives
\begin{equation}
\varepsilon(\sigma)=\frac{\sigma^2\,[4\sigma(1-\sigma)+\eta]\,(\sigma y)^2}{128\,J(\sigma y)} ,
\end{equation}
and Eq.~\eqref{eq:exist} has two roots (the saddle is the larger one) if and only if $\varepsilon<\varepsilon_{\rm exist}(y;\eta)\equiv\max_\sigma\varepsilon(\sigma)$, and none above. For $\eta=0$, $\varepsilon_{\rm exist}$ increases with $y$, from $27/4096$ at $y\to0$ to $\tfrac{(5/6)^5}{6\cdot112\,\zeta(3)}\,y^2$ at $y\to\infty$; since $\varepsilon_{\rm exist}$ increases with $\eta$, $\varepsilon<27/4096$ suffices at every temperature and for every $\eta\ge0$. For $k$ equal blocks $I^{(0)}\to I^{(0)}/k^2$ and $y\to y/k$, so that Eq.~\eqref{eq:exist} holds with $\varepsilon\to k^2\varepsilon$, $y\to y/k$ (Appendix~\ref{app:dom}): the block sector has a stationary point if and only if $k^2\varepsilon<\varepsilon_{\rm exist}(y/k;\eta)$.

The two thresholds are ordered: for $0\le\eta<8$, $k\ge2$ and all $y$,
\begin{equation}
\frac{k^2\,\varepsilon_k(Y)}{\varepsilon_{\rm exist}(y/k;\eta)}\ \ge\ \frac{8}{9\ln2}\ >\ 1 .
\label{eq:ordering}
\end{equation}
The proof is in Appendix~\ref{app:dom}. Hence wherever the sector of $k$ equal blocks has a stationary point at one loop, the sphere has the lower action at the classical radius $\alpha_+$ (the actions at the respective one-loop stationary radii are not compared): the loss of dominance for $\varepsilon>\varepsilon_k$ occurs only where the block sector has no stationary point and does not contribute as a saddle point.

\textbf{Instability of the reducible sectors in Model~A.} For $l=0$ the vector block has $\omega^2_{0,1}=\mu^2$, Eq.~\eqref{eq:omega}. On the sphere these modes are the trace and are excluded; in a reducible background $m_0-1$ of the $l=0$ multiplets are moduli of the blocks (relative positions and their off-diagonal partners), with negative mass squared $\mu^2<0$ for $\eta>0$. The reducible solutions are therefore saddle points of positive index and not local minima of the classical action. For a shift of the blocks along a torus direction by $d=\alpha_+N\rho$ the eigenvalues of the off-diagonal multiplets change by $\omega^2\to\omega^2+d^2$ (Appendix~\ref{app:dom}), and for $(1,N-1)$ the potential $V(\rho)$ of the relative position has the curvature
\begin{equation}
\frac1N\,\frac{\partial V}{\partial(\rho^2)}\Big|_{\rho=0}=\frac{16\,Y}{\sinh(Y/2)}-\frac{\eta\,r^2}{6\,\varepsilon},
\label{eq:curv}
\end{equation}
the first term from $W^{(1)}$ and the second from the mass $\tfrac23\mu^2$ of the torus directions. The curvature is positive if and only if $\varepsilon>\eta r^2\sinh(Y/2)/(96\,Y)$; for $\eta=0$ it is positive at all temperatures. For $\eta>0$ the one-loop term is bounded and the classical term is not, so that $V\to-\infty$ at large $\rho$ and the reducible sector is at best a local minimum.

The statements of this section concern the sectors of $k$ equal blocks and, at leading order in $N$, $(1,N-1)$, compared at the classical radius. General partitions, the moduli along the spatial and the thermal directions (for the spatial ones only the instability at $\rho=0$ stated above is used), the $U(1)$ sector and the measure are not treated. We do not claim that the sphere dominates the integral; what is shown is that no competitor of these types has a lower action at the classical radius where it exists as a saddle point at one loop. In Model~W the integral itself moreover requires an infrared cutoff at one loop: for $A_i=0$, vanishing holonomy, and commuting $A_a$ ($a=4,\dots,9$) with eigenvalues $\vec d_p\in\mathbb R^6$, the one-loop weight is $\prod_{p<q}\tanh^{-16}(\pi|\vec d_p-\vec d_q|/\beta)$, which tends to one at large separations, so that the integral over the eigenvalues diverges. As in Model~A at $\mu^2<0$, our statements therefore concern a saddle point and not a convergent integral; flat directions of commuting matrices are also a known issue in thermal D0-brane quantum mechanics~\cite{ahnt}.

\textbf{Relation to other matrix models.} At $y\to0$ and $\eta=0$ the thresholds above are those of the three-matrix Yang--Mills--Chern--Simons model at zero temperature~\cite{abnn,ann}, with the coefficient of the logarithm in $W^{(1)}$ changed from $1$ to $8=2+6$ (two sphere modes and the directions $a=4,\dots,9$, Eq.~\eqref{eq:Wth}). With $\tilde\alpha^4\equiv u\kappa^4N=1/\varepsilon$ the threshold $\varepsilon_{\rm exist}=27/4096$ becomes $27/512$, that is $\tilde\alpha_{\rm cr}=(512/27)^{1/4}$, and $\varepsilon_k$ becomes $(1-k^{-2})/(24\ln k)$, Sec.~6.4 of Ref.~\cite{abnn}. In that model the threshold is the lower critical point of a first-order transition from the sphere to a Yang--Mills phase, found by Monte Carlo~\cite{abnn}, and it lies on the circle of convergence of the perturbation series around the sphere~\cite{ann}; in the supersymmetric four-dimensional model the logarithm cancels and the sphere is stable at all $\tilde\alpha$~\cite{aann}. A first-order transition from the irreducible sphere to reducible configurations also occurs in the polarised IKKT model at a critical value of $\Omega^2N$~\cite{hl2}, and in matrix quantum mechanics with a Chern--Simons term the fuzzy sphere becomes unstable at a critical coupling at any temperature~\cite{kawahara_fuzzy}. Whether the present model has such a transition is not known.

In the plane-wave matrix model, whose classical vacua are the trivial vacuum and fuzzy spheres, the one-loop free energy favors the irreducible fuzzy sphere over the trivial vacuum at sufficiently high temperature in the limit of large mass~\cite{sy}, whereas a Monte Carlo integration over the gauge-field moduli gives the smallest free energy to the trivial vacuum throughout the high-temperature regime~\cite{kny}; these results are not directly comparable with ours, since here the moduli are not integrated and the plane-wave matrix model is a quantum mechanics that is supersymmetric at zero temperature.

\section{Comparison with D0 and D2 Black Holes}
\label{sec:bh}

The comparison can be made only through the logarithmic slope of the entropy, $R=d\ln S/d\ln T$. We find that to first order in the loop-expansion parameter $\varepsilon$ the slopes of the D0 and D2 black holes are not reached below the threshold $\varepsilon_0$, above which the saddle point ceases to exist at low temperature, and that above it $R$ diverges at the temperature $T_c$ at which the saddle point ceases to exist and passes through these slopes at higher temperature, where $\varepsilon$ is not small, so that the statement is conditional on higher-order terms.

\textbf{What is compared.} We compare the thermodynamics of Secs.~\ref{sec:thermo} and~\ref{sec:mass} with that of the near-extremal D0 and D2 branes at fixed $V$ and in the $SU(N)$ sector. The Bekenstein--Hawking entropies of these branes~\cite{bekenstein,hawking} vanish at $T\to0$, $S_{\rm BH}\propto T_{\rm BH}^{(9-p)/(5-p)}$ ($p=0,2$)~\cite{imsy,kt}, so the absolute entropy enters through $R=C_V/S_{\rm tot}$. For $T_{\rm BH}\propto T^\gamma$ one has $R=\gamma(9-p)/(5-p)$, i.e.\ $9/5$ and $7/3$ for $\gamma=1$; the map between $T$ and $T_{\rm BH}$ is not known, and $\gamma=1$ is an assumption. Two remarks apply. At fixed $V$ the classical term is $T$-independent, $E_{\rm cl}=0$ and $S_{\rm cl}=-I^{(0)}$; the first law $dE=T\,dS$ holds for any $W(\beta)$ and is not a test. The absolute entropy is defined only for the $SU(N)$ sector, since the constants of the $U(1)$ sector and of the holonomy depend on the measure (Sec.~\ref{sec:thermo} and Appendix~\ref{app:shift}).

In the dual quantum mechanics of Sec.~\ref{sec:thermo} the temperature $T_M$ is the one in which the D0-brane thermodynamics is usually stated. There, at leading order in $\varepsilon$ and in the scaling regime, the slope $d\ln S_M/d\ln T_M$ lies between $0$ and $2$ and takes every value in this interval, so that $9/5$ is attained and $7/3$ is not. Since $9/5$ is attained in a crossover and the limit $2$ is that of free fields, we do not regard this as evidence for a D0-brane black hole.

\textbf{Saddle point.} Where the slope is reached the shift of the saddle point by $W^{(1)}$ is not small. We therefore use the stationary point of $I^{(0)}+W^{(1)}$ itself, the larger root $\sigma_s(y)$ of Eq.~\eqref{eq:exist}, which exists if and only if $\varepsilon<\varepsilon_{\rm exist}(y;\eta)$ (Sec.~\ref{sec:dom}). With $Y_s=\sigma_sy$, the stationarity in $\sigma$ gives $E=-N^2T\hat B(Y_s)$, $\hat B(y)=16J(y)/y^2$, and
\begin{equation}
\frac{S_{\rm tot}}{N^2}=s(Y_s)-\frac{\sigma_s^4/2-2\sigma_s^3/3-\eta\sigma_s^2/4}{4\varepsilon},\qquad
\frac{C_V}{N^2}=-\frac{d}{dy}\bigl[y\hat B(Y_s)\bigr].
\label{eq:Sexact}
\end{equation}
These hold for Model~A, and for Model~W at $\eta=0$.

\textbf{Small $\varepsilon$.} To first order in $\varepsilon$, Eq.~\eqref{eq:Sexact} reduces to $S_{\rm tot}=S_{\rm cl}+S^{(1)}+\delta S$. Here $\delta S$ is the effect of the shift of the saddle point (in the gauge $\xi=1$): minimizing to second order, $W_{\rm min}=W(\alpha_+)-b_s^2/(2a)$ with $b_s=\partial_\alpha W^{(1)}$ and $a=I^{(0)\prime\prime}(\alpha_+)$, which gives $\delta S=(\tfrac12b_s^2+b_s\,T\partial_Tb_s)/a$ (Appendix~\ref{app:shift}). In the scaling regime ($r=1$ for Model~W),
\begin{equation}
\frac{S_{\rm tot}}{N^2}=\frac{r^3(3r-2)}{24\varepsilon}+s(Y)+\frac{\varepsilon\,\mathcal D(Y)}{r^3\sqrt{1+\eta}},\qquad
\frac{C_V}{N^2}=\Phi(Y)+\frac{\varepsilon\,Y\mathcal D'(Y)}{r^3\sqrt{1+\eta}},
\label{eq:Stot}
\end{equation}
with $\varepsilon=1/(u\kappa^4N)$ and
\begin{equation}
\mathcal D(y)=\hat B^2+2y\hat B\hat B'=\frac{512\,J(y)}{y\sinh y}-\frac{768\,J(y)^2}{y^4}.
\end{equation}
Terms of order $N^0$ and $\ln N$ are omitted. Since $s'=\Phi/Y$, $s(Y)$ has its minimum at $Y=y_1$, and without the shift term $S_{\rm tot}>0$ for all $y$ if and only if $\varepsilon<1/(24|s(y_1)|)$ (Model~W). For $\varepsilon\ll1$, $R=24\,\varepsilon\,\Phi(Y)/[r^3(3r-2)]+O(\varepsilon^2)$. Since $\Phi<\hat B\le8$, $R<192\,\varepsilon/[r^3(3r-2)]$, so that the slopes $R_0=9/5$ and $7/3$ require $\varepsilon>R_0\,r^3(3r-2)/192$, which is not small; there the terms $O(\varepsilon^2)$ are not negligible. Where the slope is reached, the one-loop terms are of the order of $S_{\rm cl}$, since $S^{(1)}/S_{\rm cl}=24\varepsilon\,s(Y)/[r^3(3r-2)]$.

\textbf{The slope.} The function $\varepsilon_{\rm exist}(y;\eta)$ increases with $y$ (Appendix~\ref{app:dom}), starting from $\varepsilon_0\equiv\varepsilon_{\rm exist}(0;\eta)=(3+\bar s)^3(\bar s-1)/65536$, $\bar s=\sqrt{9+8\eta}$, which increases with $\eta$. For $\varepsilon>\varepsilon_0$ the saddle exists only above the temperature $T_c(\varepsilon)$ defined by $\varepsilon_{\rm exist}(y_c;\eta)=\varepsilon$, where the two roots merge (the spinodal). There $S_{\rm tot}$ is finite with a square-root branch point, $S_{\rm tot}-S_c\propto(T-T_c)^{1/2}$, and $C_V\propto(T-T_c)^{-1/2}$, so that $R\to+\infty$ if $S_c>0$ (Appendix~\ref{app:shift}).

For $\varepsilon<\varepsilon_0$ the saddle point exists at all temperatures and, to first order, $R<192\,\varepsilon_0/[r^3(3r-2)]\le81/64<9/5$ for $0\le\eta<8$, so that the slopes are not reached. For $\varepsilon>\varepsilon_0$, $R\to+\infty$ at $T_c$, while at large $y$ in the scaling regime $C_V\to56\zeta(3)N^2/Y^2$ and $S_{\rm tot}\to S_{\rm cl}$, so that $R\to0^+$. If $S_{\rm tot}>0$ for $T>T_c$, $R$ is continuous and takes every value in $(0,\infty)$, so that the slopes $9/5$ and $7/3$ are reached at some $T>T_c$. There $\varepsilon>\varepsilon_0$ is not small, and the statement remains conditional on the two-loop term and on the higher orders.

\textbf{$N$-scaling.} At fixed $y$ and $\varepsilon$, $S=O(N^2)$, as for the D0 and D2 branes ($S\propto N^2$); we have not identified a counterpart of the term $-\tfrac{16}3\ln N$. At fixed $\kappa$ and $u$ the classical term $O(N^3)$ dominates; at fixed radius $R_{\rm fs}=\kappa N/2$, $S_{\rm cl}=\tfrac23uR_{\rm fs}^4/N$ (Model~W). The temperature dependences differ: $S_{\rm BH}\to0$ at $T\to0$ while $S_{\rm cl}$ is constant and $s(y)$ is not a power law, so the comparison is restricted to the window of the slope.

\section{Discussion and Outlook}
\label{sec:disc}

We obtained the one-loop thermodynamics of the fuzzy sphere in the finite-temperature IKKT matrix model in closed form (Sec.~\ref{sec:thermo}): a window of positive heat capacity between two $N$-dependent temperatures, a logarithmic term at low temperature and a zero-point term at high temperature. A mass term of the type generated by the compactification (Model~A) leaves the low-temperature and the leading scaling terms unchanged, shifts the radius and the terms of order $N^0$, and changes the high-temperature signs only for $\eta>\eta_0$ (Sec.~\ref{sec:mass}). Among the reducible backgrounds the sphere has the lowest classical action; wherever a sector of equal blocks has a stationary point of the one-loop action, the sphere has the lower action at the classical radius, and in Model~A these sectors are classically unstable in the relative positions of the blocks (Sec.~\ref{sec:dom}). Compared with the D0 and D2 branes, the slopes are not reached to first order below the threshold $\varepsilon_0$; above it $R$ diverges at the temperature $T_c$ at which the one-loop saddle point ceases to exist, where $C_V\propto(T-T_c)^{-1/2}$, and, if $S_{\rm tot}>0$, passes through the slopes at some $T>T_c$ (Sec.~\ref{sec:bh}). These statements hold for any $0\le\eta<8$.

We regard the results as not inconsistent with the D0 and D2 thermodynamics in the window of the slope, conditional on the assumptions of Sec.~\ref{sec:bh} and of the limitations listed below ($\gamma=1$, fixed $V$, the Myers term as an input, the two-loop term), and not as a reproduction of it.

In~\cite{prev} the sign structure $(-,+,-)$ of $C_V$ was one of the tensions with a black-hole interpretation. Below the window $C_V$ is negative because of the logarithmic term $-8(N^2-1)$, the same in both models, so that this part of the tension remains. Above the window $C_V$ is negative because of the zero-point term for $\eta<\eta_0$; for $\eta>\eta_0$ it is positive and the structure is $(-,+)$. The high-temperature sign does not affect the comparison of Sec.~\ref{sec:bh}, since the window of the slope lies in the scaling regime, where $S$ and $C_V$ are of order $N^2$. Since $\eta$ is a free parameter of Model~A, we cannot say whether $\eta>\eta_0$ is realized. The mass term enlarges the classical entropy by $r^3(3r-2)$ and thereby increases the loop-expansion parameter required to reach the slope.

The results are subject to the following limitations.
\begin{itemize}
\item The results are one-loop; the two-loop term and the shift of the saddle point are of the same order in $1/u$ and only the latter is included (Sec.~\ref{sec:oneloop}). In the three-matrix model the one-particle-irreducible two-loop term is suppressed at large $N$, and the shift of the saddle point (the quantum solution) accounts for the corrections that survive~\cite{ann,itkt,ktt}; this is not shown here. Effective actions of the plane-wave matrix model at finite temperature have been evaluated up to two loops~\cite{km}.
\item The Myers term is an input. The compactification generates masses of the pattern \eqref{eq:masses}, not a cubic term, and the masses cannot replace it, since $\kappa\to0$ at fixed $\mu^2<0$ means $\eta\to\infty$ and the background is unstable for $\eta>8$. In the undeformed model, fuzzy homogeneous spaces are not classical solutions: they appear as stationary points of the two-loop effective action, which favors four-dimensional backgrounds, whereas with the Myers term a single sphere is favored over products of spheres~\cite{kkt1,kkt2}.
\item Model~A is an effective model: the masses have the pattern generated by a torus compactification with antiperiodic fermions, which have no zero modes, whereas the thermal fermions of Model~W are kept, and $\eta$ is a free parameter (Sec.~\ref{sec:model}). For $\mu^2<0$ the classical action of Model~A is unbounded below along commuting configurations, where the commutator and Myers terms vanish and only the mass terms remain, so that the statements concern a saddle point and not a convergent integral. In Model~W the one-loop integral over commuting configurations likewise requires an infrared cutoff (Sec.~\ref{sec:dom}). A compactification of the thermal model with antiperiodic fermions along all directions is a different model, and it is not considered here.
\item We worked in the $SU(N)$ sector at fixed $V$, and dominance of the sphere over all stationary points is not established (Sec.~\ref{sec:dom}).
\item The map between $T$ and a Hawking temperature, and the choice of what is held fixed as $N\to\infty$, are assumptions of the comparison. We have taken $T=1/\beta$ as in Ref.~\cite{Laliberte:2023}; with the temperature of the T-dual quantum mechanics the same one-loop action gives $C_M>0$ at the classical radius, Eq.~\eqref{eq:dualSC}.
\end{itemize}

The fuzzy-sphere black hole of Ref.~\cite{lw} is a sphere supported by mass terms and the commutator term alone, in the BFSS model compactified on $T^3$ with half of the fermions periodic, at zero temperature. It corresponds to the limit $\kappa\to0$ at fixed $\mu^2<0$ ($\eta\to\infty$) of Model~A. In units $\alpha_+=1$ ($\mu^2=-2$), Eq.~\eqref{eq:omega} gives $\omega^2_{l,l+1}=(l+1)(l-2)$ and $\omega^2_{l,l-1}=l(l+3)$, and Eq.~\eqref{eq:Omega} the fermion levels $l$ and $l+1$: these are the spectra of Ref.~\cite{lw}, with half of the fermion degeneracies there. This limit lies outside the window $0<\eta<8$: the mode $(l,J)=(1,2)$ has $\omega^2=\mu^2<0$ (the mode $(0,1)$ is the trace), and in Ref.~\cite{lw} it is stabilized by the fermions in the Fermi-sea state, which a thermal ensemble does not contain. The entropy of Ref.~\cite{lw}, $16(N-1)\ln2+O(\ln N)$ for the half-filled top shell, is that of a non-thermal state, and is $O(N)$, whereas the one-loop thermal entropy here is $O(N^2)$. The mass assignment also differs (there the sphere is in the compact directions and the transverse mass squared is larger by $3/2$, here the torus directions are lighter by $2/3$), so that the comparison is one of spectra and not of thermodynamic functions; the thermal one-loop action of the model of Ref.~\cite{lw} is not computed here.

The polarized IKKT model~\cite{bonelli,hl1} is the unique mass deformation of \eqref{eq:ikkt} with real bosonic mass terms that preserves sixteen supersymmetries and the $SU(N)$ gauge invariance~\cite{martina}. In the normalization of \eqref{eq:Imass} it has the Myers term with $\kappa=\Omega/2$, the mass $\mu^2=3\Omega^2/32$ for the three sphere directions, $\Omega^2/32$ for the other seven directions, and a fermion mass~\cite{kmpvz1}. For the sphere directions its classical action is that of Model~A with $\eta=-3/4$: $\alpha_\pm=\tfrac12(\kappa\pm\sqrt{\kappa^2-2\mu^2})=3\Omega/8,\ \Omega/8$, and the minimum is $-\tfrac{9}{2^{13}}\Omega^4\,\Tr J^iJ^i$~\cite{kmpvz1}. This value, with $\mu^2>0$, lies outside the range $0<\eta<8$ treated here.

For $-1<\eta<0$ the spectrum around $\alpha_+$ is positive, including the mode $(l,J)=(1,0)$ with $\omega^2=\alpha_+^2(2-\hat m)$, and the formulas of Secs.~\ref{sec:thermo} and~\ref{sec:mass} hold with $0<\hat m<2$. The comparison with the reducible backgrounds changes: the modes $l=0$ are stable, and for $\eta<\eta_c\simeq-0.543$ (Appendix~\ref{app:dom}) the split $(1,N-1)$ has a lower action than the sphere at the one-loop saddle for some $(y,\varepsilon)$, so that the dominance of the sphere is not shown at $\eta=-3/4$.

Model~A and the polarized model differ also in other respects: in Model~A the torus directions have $\tfrac23\mu^2$ and the thermal direction is massless, there is no fermion mass, supersymmetry is broken by the thermal boundary condition, and there is a thermal circle. The fermion mass matters: the partition function of the polarized model diverges for $\Omega\to0$ and does not reduce to the IKKT integral~\cite{kmpvz2}, whereas Model~A reduces to Model~W for $\mu^2\to0$ by construction. A thermal version of the polarized model is not considered.

Several extensions are left for future work. The one-loop truncation can be tested by Monte Carlo simulation of the deformed model, as proposed in~\cite{prev}, and the two-loop term would show how the spinodal temperature $T_c$, above which the slopes are reached, is shifted (Sec.~\ref{sec:bh}). The spatial and thermal moduli of the reducible sectors and the general partitions are needed for a complete treatment of the competition between sectors. The compactified thermal model, with antiperiodic fermions along all directions, should be treated as a separate model, and the thermal one-loop action of the model of Ref.~\cite{lw}, whose spectrum is the limit $\eta\to\infty$ of ours, requires a treatment of its unstable modes. On the gravity side, a dual of the background and the map between $T$ and $T_{\rm BH}$ are needed for a comparison of coefficients, not only of slopes. Finally, the Euclidean model contains no notion of time, and an intrinsic temperature or horizon cannot be defined without addressing how time emerges from the matrix degrees of freedom~\cite{prev,knt,nt19,anag}.

\section*{Acknowledgments}

The author would like to thank 
the Yukawa Institute for Theoretical Physics at Kyoto University 
for hosting the workshop ``Strings and Fields 2026'' (YITP-W-26-08). 
Discussions during these meetings were invaluable in developing the ideas presented in this work. 
The author is also grateful to the organizers and speakers of 
the ``KEK Theory Seminar'' and 
the ``YITP Elementary Particle Group Seminar.''

\section*{AI Use Disclosure}

Claude (free version) was used to assist with numerical cross-checks, literature searches, and text editing, under the author's direction. The author takes full responsibility for the content of the manuscript.

\appendix

\section{Fluctuation Operators and the Zero-Point Term}
\label{app:bgexpansion}

Write $A_\mu=B_\mu+a_\mu$ with the background \eqref{eq:background}, and expand the fluctuations in the modes $e^{\ii np}$ of \eqref{eq:modes}. On the mode $n$ the thermal derivative acts as a number, $P_0\to k$, with $k=-\beta n$ for the bosons and $k=-\beta r$ for the fermions; $\Lambda_i=\mathrm{ad}\,L_i$ acts on the $N\times N$ matrices, $\sum_i\Lambda_i^2=l(l+1)$ on the harmonics $\hat Y_{lm}$. The terms of the action involving $A_0$ are $-\tfrac12\sum_N\Tr F_{0N}^2$ with $F_{0N}=[A_0,A_N]$, whose first-order part on the mode $n$ is $G_N=k\,a_N+[a_0,B_N]$; the quadratic form is $\sum_N\|G_N\|^2$ with $G_i=k\,a_i-\alpha\Lambda_ia_0$ ($i=1,2,3$) and $G_m=k\,a_m$ for the remaining directions. Hence
\begin{equation}
\|G_i\|^2=k^2\|a_i\|^2-2k\alpha\,\mathrm{Re}\langle a_i,\Lambda_ia_0\rangle+\alpha^2\|\Lambda_ia_0\|^2 ,
\end{equation}
so that $a_0$ acquires $\alpha^2l(l+1)$ and mixes with the spatial fluctuations. The gauge is fixed in the background-field Lorenz gauge $G=-\ii\sum_i[B_i,a_i]-\partial_ta_0$, with the term $\tfrac1{2\xi}\Tr G^2$ and $\xi=1$ in the main text; the mode $n$ of $G$ is $-\ii(\alpha\Lambda_ia_i+k\,a_0)$, and
\begin{equation}
\tfrac1\xi\|\alpha\Lambda_ia_i+k\,a_0\|^2=\tfrac1\xi\Bigl[\alpha^2\|\Lambda_ia_i\|^2+2k\alpha\,\mathrm{Re}\langle a_i,\Lambda_ia_0\rangle+k^2\|a_0\|^2\Bigr],
\end{equation}
whose cross term cancels the mixing at $\xi=1$. The mass terms \eqref{eq:Imass} are diagonal and add $\mu^2$ (sphere directions) or $\mu_m^2$ (directions $m=0,4,\dots,9$) to the corresponding block. The ghost operator, $c\mapsto-\delta_cG$ with $\delta_cA_i=\ii[c,A_i]$, $\delta_ca_0=-\partial_tc$, is $k^2+\alpha^2\sum_i\Lambda_i^2$, with eigenvalues $k^2+\alpha^2l(l+1)$ (multiplicity $2l+1$).

\textbf{Bosons.} For $\xi=1$ every bosonic operator is $k^2$ plus the operator at $n=0$. The three sphere directions are coupled by the Myers cross term and the static Hessian, which gives $\Delta_{ij}$ of Sec.~\ref{sec:oneloop} and, with $\nu=\mu^2$ at the stationary radius, Eq.~\eqref{eq:omega}. The thermal direction and the directions $a=4,\dots,9$ are the seven transverse directions with $k^2+\alpha^2l(l+1)+\mu_m^2$, multiplicity $2l+1$ each ($\mu_0^2=0$ in Model~A). At $\xi=1$ and $\nu=\mu^2$ the $J=l$ spatial eigenvalue is $k^2+\alpha^2l(l+1)$, equal to that of the ghost: it is also that of the thermal direction ($\mu_0^2=0$), and these two modes cancel the two ghosts, which gives Eq.~\eqref{eq:Zl}. In total there are $3(2l+1)+7(2l+1)=10(2l+1)$ bosonic modes of weight $\tfrac12$ and $2(2l+1)$ ghost modes of weight $-\tfrac12$ (in units of one real boson), a net weight $4(2l+1)$, equal to the fermionic weight $\tfrac14\cdot16(2l+1)$.

\textbf{Matsubara sums.} In zeta-function regularization~\cite{dowker_critchley,hawking_zeta} $\sum_{n\in\mathbb Z}1=0$ and $\sum_{r\in\mathbb Z+1/2}1=0$, so that the factors $\beta^2$ and $V/g^2$ drop out of the determinants, and the Matsubara sums of Sec.~\ref{sec:oneloop} are the closed forms of Appendix~B of~\cite{prev}, $b(x)=x+2\ln(1-e^{-x})$ for the bosons and $f(x)=x+2\ln(1+e^{-x})$ for the fermions, with $x=2\pi\omega/\beta$.
The effective action is
\begin{equation}
\begin{aligned}
W^{(1)}={}&\tfrac12\sum\ln(\text{bosonic eigenvalues})-\sum\ln(\text{ghost eigenvalues})\\
&-\tfrac14\sum\ln(\text{eigenvalues of the squared fermionic operator}),
\end{aligned}
\end{equation}
the last term coming from the Pfaffian of the Weyl operator~\cite{prev}. With the multiplicities of Sec.~\ref{sec:oneloop} this gives Eqs.~\eqref{eq:W1}--\eqref{eq:Wth}, the linear part of $b$ and $f$ being $W_{\rm ZPE}$ and the logarithms $W_{\rm th}$.

\textbf{Zero-point summand.} In units of $\alpha$ and with $y=l+\tfrac12$, $Z(l)=(y{+}1)\omega_++(y{-}1)\omega_-+6y\,\omega_a-8(y^2-\tfrac14)$, where $\omega_\pm^2=y^2-\tfrac14\pm\hat m(y\pm\tfrac12)$, $\omega_a^2=y^2-\tfrac14+\hat\mu_a^2$. Expanding each frequency, $\omega=y\sqrt{1+a/y+b/y^2}=y+\tfrac a2+\tfrac1y\bigl(\tfrac b2-\tfrac{a^2}8\bigr)+\cdots$, the terms of order $y^2$ and $y$ cancel: the former as $2+6-8=0$ (the sphere modes $J=l\pm1$, the directions $a$, the fermions), the latter because $\omega_\pm=y\pm\tfrac{\hat m}2+O(1/y)$ give $(y+1)\omega_++(y-1)\omega_-=2y^2+O(1)$, while $\omega_a$ has $a=0$ and contributes no term of order $y$. The constant term is
\begin{equation}
Z_\infty=1+\frac{3\hat m+\hat M}2-\frac{\hat m^2}4,\qquad\hat M=\sum_m\hat\mu_m^2=6\hat\mu_a^2,
\end{equation}
which is \eqref{eq:Zinf} in units of $\alpha$, and the term of order $1/y$ vanishes, so that $Z(l)=Z_\infty+O(l^{-2})$. For Model~W ($\hat m=\hat\mu_m=0$), $Z(l)=4C(l)=\alpha\bigl[1-\tfrac1{4(l+\frac12+\sqrt{l(l+1)})^2}\bigr]$, with $C(l)=(2l+1)\Omega_l-2\alpha\,l(l+1)$ and $\Omega_l=\alpha\sqrt{l(l+1)}$ of~\cite{prev}. Hence
\begin{equation}
W_{\rm ZPE}=\frac{2\pi}\beta\Bigl[(N-1)Z_\infty+\sum_{l\ge1}\bigl(Z(l)-Z_\infty\bigr)+O(N^{-1})\Bigr]=\frac{2\pi}\beta\bigl[NZ_\infty+O(1)\bigr];
\end{equation}
the $O(1)$ constant is a convergent sum without closed form, and is not needed.

\section{Saddle Point, Gauge Dependence, and Holonomy}
\label{app:shift}

\textbf{Scaling regime.} In this regime the summand of $W^{(1)}$ reduces to $4(2l+1)(b-f)=16\lambda\ln\tanh\tfrac x2$ ($b-f=2\ln\tanh\tfrac x2$, $\lambda=l+\tfrac12$), so $W^{(1)}=N^2\hat w(Y)+O(\ln N)$ with $\hat w(y)=16\int_0^1t\ln\tanh\tfrac{yt}2\,dt$. Off shell the $J$-eigenvalues are $\alpha^2l(l+1)+\mu^2+\nu(\alpha)\,\mathbf S\!\cdot\!\boldsymbol\Lambda$, $\nu=2\alpha(\kappa-\alpha)$ ($=\mu^2$ on shell), and $\sum_J(2J+1)\,\mathbf S\!\cdot\!\boldsymbol\Lambda=0$, so the dependence through $\nu$ is of relative order $1/N$; the frequencies scale with $\alpha$ and $\alpha\partial_\alpha=Y\partial_Y$ at fixed $T$. Using $\tfrac d{dx}\ln\tanh\tfrac x2=1/\sinh x$,
\begin{equation}
\begin{aligned}
y\,\hat w'(y)&=16\,y\int_0^1\frac{t^2}{\sinh yt}\,dt=\frac{16\,J(y)}{y^2}\equiv\hat B(y),\\
J(y)&=\int_0^y\frac{x^2}{\sinh x}\,dx .
\end{aligned}
\end{equation}

\textbf{Saddle family.} Keeping the radius $\sigma=\alpha/\kappa$ as a variable in the scaling regime, $W(\sigma)=N^2[\hat I(\sigma)+\hat w(\sigma y)]$ with $y=2\pi\kappa NT$ and $\hat I(\sigma)=(\sigma^4/2-2\sigma^3/3-\eta\sigma^2/4)/(4\varepsilon)$. Since $y\hat w'(\sigma y)=\hat B(\sigma y)/\sigma$, the stationarity $\partial_\sigma W=0$ is Eq.~\eqref{eq:exist}; it can be written $\varepsilon(\sigma;y)=\varepsilon$ with $\varepsilon(\sigma;y)=\sigma^2[2\sigma(1-\sigma)+\eta/2](\sigma y)^2/[64J(\sigma y)]$, so that $\varepsilon_{\rm exist}=\max_\sigma\varepsilon(\sigma;y)$. For the saddle $\sigma_s(y)$ one has $dW_s/dT=\partial_TW|_{\sigma_s}$, hence $E=-T\theta W|_{\sigma_s}=-N^2T\hat B(Y_s)$ with $Y_s=\sigma_sy$, $S=\beta E-W_s$ and $C_V=\partial_TE$, which give Eq.~\eqref{eq:Sexact} with $s=-\hat B-\hat w$, where $\hat w(y)=8\ln\tanh\tfrac y2-8J(y)/y^2$ by partial integration.

\textbf{Small $\varepsilon$.} Consider $W(\alpha;T)=I^{(0)}(\alpha)+W^{(1)}(\alpha;T)$ as a function of the radius $\alpha$ at fixed $\kappa$, $\mu^2$, $\mu_m^2$. Let $a=I^{(0)\prime\prime}(\alpha_+)$ and $b_s=\partial_\alpha W^{(1)}(\alpha_+;T)$. Since $a=O(u)$ and $b_s=O(u^0)$, the stationary radius is $\alpha_+-b_s/a$, a shift of order $u^{-1}$, and
\begin{equation}
W=I^{(0)}(\alpha_+)+W^{(1)}(\alpha_+)-\frac{b_s^2}{2a}+O(u^{-2}).
\end{equation}
Because $a$ does not depend on $T$, $\delta S=-\partial_T(T\,\delta W)=\partial_T\bigl(Tb_s^2\bigr)/(2a)$, i.e.\ $\delta S=(\tfrac12b_s^2+b_s\theta b_s)/a$ with $\theta=T\partial_T$, and $\delta C_V=\theta\,\delta S$. With $I^{(0)}$ of \eqref{eq:Icl} and $\mu^2=2\alpha_+(\kappa-\alpha_+)$,
\begin{equation}
a=\tfrac14uN(N^2-1)\,(6\alpha_+^2-4\kappa\alpha_++\mu^2)=\tfrac12uN(N^2-1)\,\alpha_+(2\alpha_+-\kappa)\simeq\tfrac12u\kappa^2N^3\,r\,(2r-1).
\end{equation}

In the scaling regime $\alpha\partial_\alpha=Y\partial_Y$ and $\theta\to Y\partial_Y$, so that $\alpha_+b_s=N^2\hat B(Y)$ and $\tfrac12\hat B^2+Y\hat B\hat B'=\tfrac12\mathcal D$ with $\mathcal D$ of Sec.~\ref{sec:bh}. Hence
\begin{equation}
\delta S=\frac{N^4\mathcal D(Y)}{2\alpha_+^2a}=\frac{N^2\varepsilon\,\mathcal D(Y)}{r^3(2r-1)},\qquad 2r-1=\sqrt{1+\eta},
\end{equation}
which is the last term of \eqref{eq:Stot}.

To first order in $\varepsilon$, with $\hat I''(r)=r(2r-1)/(2\varepsilon)$, $\sigma_s=r-2\varepsilon\hat B(Y)/[r^2(2r-1)]$ and $W_s=W(r)-N^2\varepsilon\hat B^2/[r^3(2r-1)]$, which reproduces the $\delta S$ above.

\textbf{Spinodal.} Let $\varepsilon>\varepsilon_{\rm exist}(0;\eta)$ and let $y_c$ be the solution of $\varepsilon_{\rm exist}(y_c;\eta)=\varepsilon$, with the maximum at $\sigma_c$. At $(\sigma_c,y_c)$, $\partial_\sigma\varepsilon=0$, $\partial_\sigma^2\varepsilon<0$ and $\partial_y\varepsilon>0$ ($z^2/J(z)$ increases with $z$). For the larger root, $\varepsilon(\sigma;y)=\varepsilon$ gives $(\sigma_s-\sigma_c)^2=2\,\partial_y\varepsilon\,(y-y_c)/|\partial_\sigma^2\varepsilon|$, so that $d\sigma_s/dy\propto(y-y_c)^{-1/2}$ and $dY_s/dy\simeq y_c\,d\sigma_s/dy$. With $\hat B'<0$, Eq.~\eqref{eq:Sexact} gives
\begin{equation}
\frac{C_V}{N^2}=\frac{\mathcal A}{\sqrt{y-y_c}}+O(1),\qquad \mathcal A=|\hat B'(Y_c)|\,y_c^2\sqrt{\frac{\partial_y\varepsilon}{2\,|\partial_\sigma^2\varepsilon|}},\qquad
\frac{S_{\rm tot}-S_c}{N^2}=\frac{2\mathcal A}{y_c}\sqrt{y-y_c}+\cdots,
\end{equation}
the last from $C_V=y\,dS/dy$; the derivatives are taken at $(\sigma_c,y_c)$. For $\eta=0$ and $y_c\gg1$, $J\to\tfrac72\zeta(3)$ gives, up to terms of order $e^{-y_c}$, $\sigma_c=5/6$ and $\varepsilon=(5/6)^5y_c^2/[672\,\zeta(3)]$, so that $\hat I(\sigma_c)=-1512\,\zeta(3)/(25\,y_c^2)$ and $s(Y_c)=-1008\,\zeta(3)/(25\,y_c^2)$, and $S_c/N^2=s(Y_c)-\hat I(\sigma_c)=504\,\zeta(3)/(25\,y_c^2)>0$.

\textbf{Gauge dependence.} In summary, $W^{(1)}(\alpha_+)$ is gauge independent, while $b_s$ depends on $\xi$ only through terms suppressed by $\ln N/N^2$, so that the leading-order results hold in any gauge. The results are in the background-field Lorenz gauge of Sec.~\ref{sec:oneloop}, with gauge parameter $\xi=1$ and gauge-fixing term $\tfrac1{2\xi}|P_Ma_M|^2$. Only the $J=l$ block of the spatial fluctuations and the component $a_0$ depend on $\xi$. With $g=k^2+\alpha^2l(l+1)$ and $\nu=2\alpha(\kappa-\alpha)$ these modes form a $2\times2$ block,
\begin{equation}
M(\xi)=\mathrm{diag}\bigl(g+\mu^2-\nu,\ g+\mu_0^2\bigr)+\bigl(\xi^{-1}-1\bigr)g\,ee^{\mathsf T},\quad e=(\cos\chi,\sin\chi),\ \cos^2\chi=\tfrac{\alpha^2l(l+1)}{g},
\end{equation}
which is diagonal at $\xi=1$; for $l=0$, $a_0$ has $k^2/\xi+\mu_0^2$. With $\delta\equiv\mu^2-\nu$ ($\mu_0^2=0$ in both models), the determinant of this block is $\xi^{-1}\bigl[g^2+\delta\,(k^2+\xi\alpha^2l(l+1))\bigr]$, so that, up to a constant independent of $\alpha$,
\begin{equation}
\xi\partial_\xi W^{(1)}=\frac12\sum_{l}(2l+1)\sum_k\frac{\xi\,\delta\,\alpha^2l(l+1)}{g^2+\delta\,(k^2+\xi\alpha^2l(l+1))},\qquad \partial_\alpha I^{(0)}=\tfrac14uN(N^2-1)\,\alpha\,\delta,
\end{equation}
which is the one-loop Nielsen relation~\cite{nielsen,fukuda_kugo} $\xi\partial_\xi W^{(1)}=\mathcal C^{(1)}\partial_\alpha I^{(0)}$. For $\mu_0^2\neq0$ the blocks with $k\neq0$ contain the term $\xi k^2\mu_0^2$ and the relation fails (at $k=0$ it still holds).

The Nielsen identity, $\xi\partial_\xi W=\mathcal C\,\partial_\alpha W$ with $\mathcal C=\mathcal C^{(1)}+\mathcal C^{(2)}+\cdots$, $\mathcal C^{(j)}=O(u^{-j})$, gives order by order $\xi\partial_\xi I^{(0)}=0$, $\xi\partial_\xi W^{(1)}=\mathcal C^{(1)}\partial_\alpha I^{(0)}$, $\xi\partial_\xi W^{(2)}=\mathcal C^{(1)}\partial_\alpha W^{(1)}+\mathcal C^{(2)}\partial_\alpha I^{(0)}$. The two-loop order is used with $b_s$ the total derivative: the dependence of $W^{(1)}$ on the background of the gauge-fixing function is proportional to $\partial_\alpha I^{(0)}$ (generalized Nielsen identity), hence vanishes at $\alpha_+$, so that $b_s$ coincides with the derivative with respect to the mean field up to $O(u^{-1})$. At $\alpha_+$, where $\partial_\alpha I^{(0)}=0$: $W^{(1)}(\alpha_+)$ is gauge independent; $\xi\partial_\xi b_s=a\,\mathcal C^{(1)}(\alpha_+)$, so $b_s$ and $\delta S$ alone are gauge dependent; and $W^{(2)}(\alpha_+)-b_s^2/(2a)$ is gauge independent.

Since $\partial_\alpha\delta|_{\alpha_+}=2\kappa\sqrt{1+\eta}$, $b_s(\xi)=b_s(0)+\xi\,\Upsilon$ is exactly linear in $\xi$, with
\begin{equation}
\Upsilon=\kappa\sqrt{1+\eta}\,\alpha_+^2\sum_{l=1}^{N-1}(2l+1)\,l(l+1)\sum_k\bigl(k^2+\alpha_+^2l(l+1)\bigr)^{-2}>0 .
\end{equation}
The $k=0$ term of $\Upsilon$ is $\sqrt{1+\eta}\,(H_{N-1}+H_N-1)/(\kappa r^2)\simeq\sqrt{1+\eta}\,(2\ln N+2\gamma_{\rm E}-1)/(\kappa r^2)$, and the terms with $k\neq0$ are of order $N^0$ at fixed scaling variable $Y$; since $b_s=O(N^2)$, the gauge-dependent part of $b_s$ is smaller than $b_s$ by a factor of order $\ln N/N^2$ (for Model~W $\ln N/(4N^2)$ at small $Y$), so that the leading-order expressions above hold in any gauge. The gauge-independent quantity is $\delta S$ together with the two-loop term, whose $N$-dependence is not computed (it could be enhanced by nonplanar contributions, whose UV/IR mixing~\cite{mvs} appears on the fuzzy sphere in the planar limit~\cite{cms}); the comparison of $\delta S$ with the complete correction of order $1/u$ is therefore not decided.

\textbf{Holonomy of $SU(N)$.} The constant mode of $A_0$ is $c\,\mathbf 1+h$ with $\Tr h=0$. The saddle has $h=0$: the background is invariant under the simultaneous rotation of $(A_1,A_2,A_3)$ and the conjugation by $D(R)$, so that a term linear in $h$ must be proportional to the unit matrix and vanishes for traceless $h$. The modes $h=\sum y_{l\mu}\hat Y_{l\mu}$ have the squared mass $\alpha^2l(l+1)$ (they are the $a_0^{(0)}$ modes of Sec.~\ref{sec:oneloop}) and, in the Gaussian approximation, $\langle\Tr h^2\rangle=(2H_N-1-1/N)/(c_N\alpha^2)$, with $H_N$ the harmonic number and $c_N\propto V/g^2$ the coefficient of the quadratic action. The winding $h_j\to h_j-\beta m_j$ can be neglected if $4\pi^2(2H_N-1-1/N)/(Nc_N\alpha^2\beta^2)\ll1$, which is part of the validity of the expansion about $h=0$. The one-loop curvature of $h$ is gauge dependent (previous paragraph) and has no gauge-invariant meaning by itself.

\section{Heat Capacity and Entropy in the Scaling Regime}
\label{app:scaling}

For a mode of weight $m$ with $W_{\rm mode}=m\,g(x)$, $x=2\pi\omega T$, one has $E=-m\,Tx\,g'(x)$ and $C_V=-m\,(x^2g')'$. For $g=b,f$ of Sec.~\ref{sec:oneloop}, $b'=\coth\frac x2$, $f'=\tanh\frac x2$, so that
\begin{equation}
C_V=-\sum_{\rm modes}\,m\,h(x),\qquad h_B(x)=\bigl(x^2\coth\tfrac x2\bigr)',\quad h_F(x)=\bigl(x^2\tanh\tfrac x2\bigr)',\quad h_B-h_F=\Bigl(\frac{2x^2}{\sinh x}\Bigr)'.
\end{equation}
With the multiplicities and frequencies of \eqref{eq:omega}, and $y_l=l+\tfrac12$,
\begin{multline}
C_V=-\sum_{l=1}^{N-1}F(y_l),\quad F=(y{+}1)h_B(x_+)+(y{-}1)h_B(x_-)+6y\,h_B(x_a)\\
-4(y{+}\tfrac12)h_F(x^F_+)-4(y{-}\tfrac12)h_F(x^F_-),
\label{eq:Fsum}
\end{multline}
with $x=2\pi T\omega$ and, in units of $\alpha$, $\omega_\pm^2=y^2-\tfrac14\pm\hat m(y\pm\tfrac12)$, $\omega_a^2=y^2-\tfrac14+\hat\mu_a^2$, $\Omega^F_\pm=y\mp\tfrac12$, where $\hat m=\mu^2/\alpha^2$, $\hat\mu_a^2=\mu_a^2/\alpha^2$; as in Eq.~\eqref{eq:Zl}, the $J=l$ sphere mode and the thermal mode have cancelled the ghosts. Model~W is $\hat m=\hat\mu_a^2=0$.

\textbf{Expansion.} Let $t=2\pi\alpha T$, $X=t\,y$ and $Y=tN$ (fixed as $N\to\infty$). For each mode $x=X\sqrt{1+at/X+bt^2/X^2}=X+\tfrac{at}2+\tfrac{t^2}X\bigl(\tfrac b2-\tfrac{a^2}8\bigr)+\cdots$, with $a=\pm\hat m$ for $J=l\pm1$, $a=0$ for the directions $a=4,\dots,9$, $a=\mp1$ for $\Omega^F_\pm$. Then $F=t^{-1}F_{-1}+F_0+tF_1+\cdots$, with
\begin{align}
F_{-1}&=8X\,(h_B-h_F),\qquad F_0=0,\\
F_1&=\tfrac{\hat m^2}4\bigl(Xh_B''-h_B'\bigr)+\Bigl(\tfrac{3\hat m+\hat M}2-1\Bigr)h_B'+2h_F'-Xh_F'',\qquad\hat M=6\hat\mu_a^2 .
\end{align}
$F_0$ vanishes pair by pair: the contributions of $J=l\pm1$ are $\pm(\tfrac{\hat m}2Xh_B'+h_B)$, those of the two fermionic towers $\pm(2Xh_F'-2h_F)$.

\textbf{Euler--Maclaurin.} The sum is over the half-integers $y_l$; the midpoint formula gives $\sum_{l=0}^{N-1}G(l+\tfrac12)=\int_0^NG\,dy-\tfrac1{24}\bigl[G'(N)-G'(0)\bigr]+O(G''')$ with $G(y)$ the summand $F$ of Eq.~\eqref{eq:Fsum}, so that $\int_0^NG\,dy=t^{-1}\int_0^YF\,dX$ and $G'=tF_X$. The term $l=0$ is subtracted: all its arguments are $O(t)$, so that, with $h_B(0)=2$ and $h_F(0)=0$, $G(\tfrac12)=4h_B(0)=8$ whatever the masses, and $F_{-1}'(0)=8h_B(0)-8h_F(0)=16$. Hence
\begin{equation}
C_V=-\frac{N^2}{Y^2}\int_0^YF_{-1}\,dX-\int_0^YF_1\,dX+\frac1{24}\bigl(F_{-1}'(Y)-16\bigr)+8+O(N^{-2}).
\label{eq:EM}
\end{equation}
\emph{Leading term.} By parts, $\int_0^Y8X\bigl(\tfrac{2X^2}{\sinh X}\bigr)'dX=\tfrac{16Y^3}{\sinh Y}-16J(Y)$, so that $-\tfrac{N^2}{Y^2}\int F_{-1}=N^2\Phi(Y)$ with $\Phi$ of \eqref{eq:Phi}. \emph{Order $N^0$.} $F_1$ is a sum of terms $A\,h'+B\,X\,h''$, with $\int_0^Y(Ah'+BXh'')\,dX=A[h(Y)-h(0)]+B[Yh'(Y)-h(Y)+h(0)]$. Evaluating \eqref{eq:EM} gives, for $\hat m=\hat M=0$,
\begin{equation}
\rho_{{\rm tot},W}(Y)=\tfrac43h_B-\tfrac{10}3h_F+Y\bigl(\tfrac13h_B'+\tfrac23h_F'\bigr)+\tfrac{16}3,
\label{eq:rhoW}
\end{equation}
and for general masses Eq.~\eqref{eq:rhoA}, with $\mathrm{STr}M^2/\alpha^2=3\hat m+\hat M$. Limits: $h_B(0)=2$ gives $\rho_{{\rm tot},W}\to8$ and no mass dependence at $Y\to0$; $h_B\simeq2Y$, $h_F\simeq2Y$, $h_B'\simeq h_F'\simeq2$ at large $Y$ give $\rho_{{\rm tot},W}\to\tfrac{16}3-2Y$ and, in Model~A, $\rho_{{\rm tot},A}\to\tfrac{16}3-\hat m^2+\mathrm{STr}M^2/\alpha^2-2Y\,Z_\infty/\alpha$ with $Z_\infty$ of \eqref{eq:Zinf}.

\textbf{Entropy.} For $y\ll1$ all $x\ll1$, and each of the $8(N^2-1)$ bosonic modes contributes $\ln x$ to $W$ and each fermionic mode $-\ln2$, so that $W=8(N^2-1)\ln(\pi\kappa T)+4\Lambda(N)$ and $S=-8(N^2-1)\bigl[\ln(\pi\kappa T)+1\bigr]-4\Lambda(N)$ up to terms of order $y^2$. By the Euler--Maclaurin formula, $\Lambda(N)=2N^2\ln N-N^2-\tfrac23\ln N+O(1)$, and with $\pi\kappa T=y/2N$ this becomes
\begin{equation}
S=N^2\Bigl[-8\ln\frac y2-4\Bigr]+8\ln y-\frac{16}3\ln N+O(1).
\end{equation}
The first term is the small-$y$ limit of $N^2s(y)$. At fixed $N$ one has $C_V=y\,\partial_yS$; integrating $C_V=N^2\Phi+\rho_{{\rm tot},W}$ in $y$ from this region, with $y\,s'=\Phi$, therefore gives $S=N^2s(y)-\tfrac{16}3\ln N+O(1)$ at fixed $y$.

\textbf{Zeros of $C_V$.} $\Phi=16G/y^2$, $G(y)=J(y)-y^3/\sinh y$, $G(0)=0$, $G(\infty)=J(\infty)=\tfrac72\zeta(3)>0$, and $G'=\frac{y^2}{\sinh y}\,(y\coth y-2)$. Since $y\coth y$ increases from $1$, $G'$ changes sign once, from negative to positive, at the solution of $y\coth y=2$: $G$ decreases from $0$ and then increases to $G(\infty)>0$, hence $G$, and $\Phi$, has exactly one zero $y_1>0$, with $\Phi<0$ before and $\Phi>0$ after it.

At large $Y$, $J\to\tfrac72\zeta(3)$, so that $C_V\simeq56\zeta(3)N^2/Y^2+c_A-2zY$, $z=Z_\infty/\alpha$, $c_A=\tfrac{16}3-\hat m^2+\mathrm{STr}M^2/\alpha^2$. For $z>0$ the zero $Y_2$ solves $Y^3-\tfrac{c_A}{2z}Y^2=28\zeta(3)N^2/z$, i.e.\ $Y_2=(28\zeta(3)N^2/z)^{1/3}+c_A/(6z)+O(N^{-2/3})$. Model~W ($z=1$, $c_A=16/3$) gives the $y_2$ of Sec.~\ref{sec:thermo}.

\section{Generated Masses and Lattice Sums}
\label{app:masses}

In the set-up of Ref.~\cite{Laliberte:2024} the zero-mode effective action at $O(\lambda^2)$ is, in Euclidean signature,
\begin{equation}
S_{\rm eff}^0=\lambda^2\Bigl\{-\tfrac14\Tr[A_\mu,A_\nu]^2-8\bigl(S_{F}^{(1)}-S_{B}^{(1)}\bigr)M\,\Tr A_\mu^2-8\bigl[S_F^{(1)}-S_B^{(1)}-2\bigl(S_F^{(2)}-S_B^{(2)}\bigr)\bigr]M\,\Tr A_a^2\Bigr\},
\end{equation}
with $\mu$ the non-compact and $a$ the compact directions, and
\begin{equation}
S^{(1)}=\sum k^{-2},\qquad S^{(2)}=\sum k_1^2\,k^{-4},
\end{equation}
over the bosonic lattice $\mathbb Z^6\setminus\{0\}$ and the fermionic lattice $(\mathbb Z+\tfrac12)^6$, $k=2\pi Ln=Pn$; for the torus alone $S^{(1)}=6S^{(2)}$ in both cases. The coefficients of the masses $\tfrac12m_\mu^2\Tr A_\mu^2$ (here $\mu$ runs over all ten directions) are therefore $m_\mu^2=-16\,D\,M$ for the non-compact and $m_a^2=-\tfrac{32}3D\,M$ for the compact directions, $D=S_F^{(1)}-S_B^{(1)}$, where $M$ is the matrix size of Ref.~\cite{Laliberte:2024}. With $M\to N$ this gives Eq.~\eqref{eq:masses}, $m_\mu^2=-16\,N\,c_\mu$, with $c_\mu=D$ ($\mu=0,\dots,3$) and $c_a=\tfrac23D$.

\textbf{Coefficient.} The coefficients are obtained from the second order of the one-loop determinant of the non-zero modes in the background of the zero modes $A_\mu$ ($\mu$ non-compact, $k_\mu=0$). The operator on the gauge fields is $k^2+X$, $X=\sum_\mu\mathrm{ad}A_\mu\,\mathrm{ad}A_\mu$, and the spin term $2\ii F_{MN}$ gives no contribution at second order, since $F_{MM}=0$; for the fermions the term $\tfrac{\ii}2\Gamma^{MN}F_{MN}$ is traceless. Counting $10$ gauge fields, $-2$ ghosts and $-8$ fermions (in units of $\tfrac12\mathrm{tr}\ln$), the second order is $-4\,(S_F^{(1)}-S_B^{(1)})\,\mathrm{tr}_{\rm adj}X=-8\,D\,N\,\Tr A_\mu^2$, which is Eq.~(70) of~\cite{Laliberte:2024} with $M\to N$. The factor $N$ in Eqs.~(73)--(74) of~\cite{Laliberte:2024} does not appear in Eqs.~(69)--(70), and we use the latter.

\textbf{Closed form of $D$.} For $L=1$, $D=\tfrac1{4\pi^2}\bigl[E_F(1)-E_B(1)\bigr]$, where $E_B(z)=\sum'_{n\in\mathbb Z^6}|n|^{-2z}$, $E_F(z)=\sum_{v\in(\mathbb Z+\frac12)^6}|v|^{-2z}$ are continued analytically: with a common regulator the divergent parts of the two sums are equal, and in the heat-kernel form $\frac1{4\pi}\int_0^\infty ds\,[\theta_2^6(s)-\theta_3^6(s)+1]$, $\theta_3=\sum_me^{-\pi sm^2}$, $\theta_2=\sum_me^{-\pi s(m+1/2)^2}$, the integrand tends to $1$ for $s\to0$ (by Poisson's formula $\theta_2^6-\theta_3^6\sim-24\,s^{-3}e^{-\pi/s}$) and to $0$ for $s\to\infty$, so the regulator can be removed. The Epstein functional equation, for $a\in\mathbb R^6$, reads
\begin{equation}
\pi^{-z}\Gamma(z)\sum_{v\in\mathbb Z^6+a}'|v|^{-2z}=\pi^{z-3}\Gamma(3-z)\sum_{n\in\mathbb Z^6}'e^{2\pi\mathrm i\,n\cdot a}|n|^{-2(3-z)},
\end{equation}
with $a=0$ for $E_B$ and $a=(\tfrac12,\dots,\tfrac12)$ for $E_F$, and no pole at $z=1$. At $z=1$, $E_B(1)=\pi^{-1}E_B(2)$ and $E_F(1)=\pi^{-1}T(2)$, with $T(w)=\sum'(-1)^{n_1+\dots+n_6}|n|^{-2w}$.

Since $(-1)^{n_1+\dots+n_6}=(-1)^{|n|^2}$, both sums are Dirichlet series of the number of representations $r_6(m)$ as a sum of six squares, $E_B(w)=\sum_mr_6(m)m^{-w}$ and $T(w)=\sum_m(-1)^mr_6(m)m^{-w}$. By Jacobi's formula $r_6(m)=16\,a(m)-4\,b(m)$, $a(m)=\sum_{d|m}\chi(m/d)d^2$, $b(m)=\sum_{d|m}\chi(d)d^2$, with $\chi$ the odd character mod~4 ($\chi(2)=0$),
\begin{equation}
A(w)\equiv\sum_ma\,m^{-w}=L(w,\chi)\zeta(w-2),\qquad B(w)\equiv\sum_mb\,m^{-w}=\zeta(w)L(w-2,\chi),
\end{equation}
and, since $a(2^km')=4^ka(m')$ and $b(2^km')=b(m')$ for odd $m'$, the contribution of even $m$ is $2^{2-w}A(w)$ and $2^{-w}B(w)$. Thus
\begin{equation}
E_B(w)=16A-4B,\qquad T(w)=16A\,(2^{3-w}-1)-4B\,(2^{1-w}-1),
\end{equation}
\begin{equation}
T(w)-E_B(w)=16A(w)\bigl(2^{3-w}-2\bigr)-4B(w)\bigl(2^{1-w}-2\bigr).
\end{equation}
At $w=2$ the first term vanishes, and $B(2)=\zeta(2)L(0,\chi)=\tfrac{\pi^2}6\cdot\tfrac12=\tfrac{\pi^2}{12}$, so $T(2)-E_B(2)=-4B(2)\bigl(\tfrac12-2\bigr)=\tfrac{\pi^2}2$ (the Catalan constant $L(2,\chi)$ drops out of the difference). Therefore
\begin{equation}
D=\frac{E_F(1)-E_B(1)}{4\pi^2}=\frac{T(2)-E_B(2)}{4\pi^3}=\frac1{8\pi}.
\end{equation}

\textbf{Sum rule.} For the torus lattice the weighted sums $E_a=\sum_Fk_a^2k^{-4}-\sum_B'k_a^2k^{-4}$ ($a$ a torus direction) are equal, and $\sum_ak_a^2=k^2$ gives $E_a=D/6$. The coefficients of the masses are $c_\mu=D$ for the four non-compact directions ($k_\mu=0$) and $c_a=D-2E_a=\tfrac23D$ for the six compact ones, so that $\sum_\mu c_\mu=4D+6\cdot\tfrac23D=8D$ and, with $m_\mu^2=-16Nc_\mu$, Eq.~\eqref{eq:masses}. In the model the thermal direction is not in the lattice and $\mu_0^2=0$ (Sec.~\ref{sec:model}); the sum rule is that of the torus alone.

\textbf{Self-energy of $a_0^n$.} We show that $\Pi_{00}=0$ for $n\neq0$. Let the background $a_M$ carry the momentum $q=\beta n\,e_0$ ($n\neq0$, torus momentum zero), and let the loop run over the non-zero torus modes $\ell=(\ell_0,\ell_a)$: $\ell_a\in P\,\mathbb Z^6\setminus\{0\}$, $\ell_0\in\beta\mathbb Z$ for the gauge fields and ghosts, and $\ell_a\in P(\mathbb Z+\tfrac12)^6$, $\ell_0\in\beta(\mathbb Z+\tfrac12)$ for the fermions; the Matsubara modes of the torus zero modes are not integrated out. With $G(\ell)=\ell^{-2}$, the second order of each real adjoint component of $\tfrac12\mathrm{tr}\ln(P^2)$ is $\sum_\ell T_{MN}\,a_M(-q)a_N(q)$,
\begin{equation}
T_{MN}=\delta_{MN}G(\ell)-\tfrac12(2\ell+q)_M(2\ell+q)_N\,G(\ell)G(\ell+q),
\end{equation}
and the spin terms $-\tfrac14\mathrm{tr}\,(2\mathrm iF)^2$ and $+\tfrac18\mathrm{tr}\,(\tfrac{\mathrm i}2F_{MN}\Gamma^{MN})^2$ give $\mp4\,(q^2\delta_{MN}-q_Mq_N)\,G(\ell)G(\ell+q)$ for the gauge fields and the fermions. With the weights of the Coefficient paragraph (orbital $8$ for gauge fields plus ghosts, $-8$ for fermions),
\begin{equation}
\Pi_{MN}(q)=\sum_{\Lambda_B}\bigl[8T_{MN}-4(q^2\delta_{MN}-q_Mq_N)GG\bigr]-\sum_{\Lambda_F}\bigl[8T_{MN}-4(q^2\delta_{MN}-q_Mq_N)GG\bigr].
\end{equation}
(For equal lattices the orbital weights $10-2-8$ and the spin terms cancel, as for unbroken supersymmetry.) The spin term is transverse, and $q_MT_{MN}=h_N(\ell+q)-h_N(\ell)$ with $h_N(\ell)=(\ell_N-\tfrac12q_N)G(\ell)$. Both lattices are invariant under $\ell_0\to\ell_0+\beta n$, and so is the excluded set $\ell_a=0$; for a gauge-covariant (proper-time) regularization of the determinant the sums of the right-hand side therefore cancel, $q_M\Pi_{MN}(q)=0$. For $q=\beta n\,e_0$ this gives $\Pi_{00}=0$ for $n\neq0$, whatever the gauge parameter, since at one loop its dependence is proportional to the classical equation of motion, i.e.\ to $q^2\delta_{MN}-q_Mq_N$.

For $n=0$ there is no constraint: the zero mode $a_0^0$, a Wilson line, would receive a mass from the torus pattern; it contributes to $W$ a term independent of $T$ (the $n=0$ Matsubara mode gives $\tfrac12\sum_l(2l+1)\ln\bigl[1+\mu_0^2/(\alpha^2l(l+1))\bigr]=O(\ln N)$), i.e.\ a constant of order $\ln N$ in $S$, and nothing to $E$ and $C_V$, and it is not included in the model.

\textbf{Normalization.} In \eqref{eq:Imass} the mass term $\tfrac12m_\mu^2\Tr_N(A_\mu^{-n}A_\mu^{\,n})$ carries no factor $V$, since the second order of a one-loop determinant does not depend on the prefactor $V/g^2$ of the action. Accordingly $\eta=-2\mu^2/\kappa^2=32\,ND/(u\kappa^2)=16\pi\,\varepsilon\,(N\kappa/P)^2$.

\section{Reducible Backgrounds}
\label{app:dom}

Let $A_i=s\,L_i$ with $L_i=\bigoplus_aL_i^{(n_a)}$, $[L_i,L_j]=\ii\epsilon_{ijk}L_k$, $\Tr L_iL_i=c_{\rm tot}=\sum_an_a(n_a^2-1)/4$ and $\Tr L_i=0$ (so that the background is in the $SU(N)$ sector); the other matrices vanish. Using $[A_i,A_j]=\ii s^2\epsilon_{ijk}L_k$,
\begin{equation}
-\tfrac14\sum_{ij}\Tr[A_i,A_j]^2=\tfrac12s^4c_{\rm tot},\quad
\epsilon_{ijk}\Tr\bigl([A_i,A_j]A_k\bigr)=2\ii s^3c_{\rm tot},\quad
\tfrac12\mu^2\Tr A_iA_i=\tfrac12\mu^2s^2c_{\rm tot},
\end{equation}
so that $I^{(0)}=u\,c_{\rm tot}f(s)$, $f(s)=\tfrac12s^4-\tfrac23\kappa s^3+\tfrac12\mu^2s^2$, which is Eq.~\eqref{eq:Icl} for $n_1=N$. The variation with respect to $A_i$ is $u\bigl([A_j,[A_j,A_i]]+\ii\kappa\,\epsilon_{ijk}[A_j,A_k]+\mu^2A_i\bigr)$; at $A=sL$ the three terms are $2s^3L_i$, $-2\kappa s^2L_i$ and $\mu^2sL_i$, so the equations of motion reduce to $s(2s^2-2\kappa s+\mu^2)L_i=0$, independently of the $n_a$. All blocks have the radius $\alpha_+$. On shell $\mu^2=2\alpha_+(\kappa-\alpha_+)$ and
\begin{equation}
f(\alpha_+)=\alpha_+^3\Bigl(\frac\kappa3-\frac{\alpha_+}2\Bigr)=-\frac{\kappa^4}{6}\,r^3(3r-2),
\end{equation}
negative for $r>2/3$, i.e.\ $\eta>-8/9$, hence for all $\eta>0$. With $\sum_an_a=N$, $c(N)-c_{\rm tot}=\tfrac14\bigl(N^3-\sum_an_a^3\bigr)$, and $S_{\rm cl}=u\,c(N)|f|$ gives Eq.~\eqref{eq:DeltaI}. For $k$ equal blocks $\Delta I^{(0)}=N^2(1-k^{-2})\,r^3(3r-2)/(24\varepsilon)$ at leading order, and for $(1,N-1)$ it is $(N-1)\,r^3(3r-2)/(8\varepsilon)$.

\textbf{Spin content.} For $A_i=sL_i$ the momenta act on $\mathrm{End}(V)$ as $P_i=s\Lambda_i$, $\Lambda_i=[L_i,\,\cdot\,]$, and the field strength $F_{ij}=-s^2\epsilon_{ijk}\Lambda_k$; the operators of Appendix~\ref{app:bgexpansion}, the ghost operator and the squared fermionic operator are functions of $\Lambda_k$, $k_0$ and the masses only. On a spin-$l$ multiplet they have the eigenvalues of Eqs.~\eqref{eq:omega} and~\eqref{eq:Omega} with $l$ half-integer allowed; for $l=\tfrac12$ the branch $J=l-1$ has multiplicity $2l-1=0$, and for $l=0$ only $J=1$ exists. The multiplicities follow from $V_{n_a}\otimes V_{n_b}^*=\bigoplus_{l=|j_a-j_b|}^{j_a+j_b}(\text{spin }l)$, $j_a=(n_a-1)/2$, with $\sum_lm_l(2l+1)=N^2$. For $k$ equal blocks $m_l=k^2$ for $l=0,\dots,N/k-1$. For $(1,N-1)$, relative to the sphere ($m_l=1$ for $l\le N-1$): $\delta m_0=+1$, $\delta m_{(N-2)/2}=+2$ (the two off-diagonal blocks), $\delta m_{N-1}=-1$, with $\sum\delta m_l(2l+1)=1+2(N-1)-(2N-1)=0$.

\textbf{The functions $\psi_k$ and $\varphi$.} In the scaling regime $w(l)\simeq16\lambda\ln\tanh(Y\lambda/2N)$, $\lambda=l+\tfrac12$ (Appendix~\ref{app:shift}), and $\hat w(y)=16\int_0^1t\ln\tanh\frac{yt}2\,dt$, $\hat w'(y)=16J(y)/y^3>0$. For $k$ equal blocks $W_{\rm red}=k^2W_{\rm irr}(N/k)$, with $N/k$ in place of $N$ at the same $T$, i.e.\ $Y\to Y/k$, which gives Eq.~\eqref{eq:psik}. Then
\begin{equation}
\frac{d}{dY}\bigl(-\psi_k\bigr)=\frac{16}{Y^3}\Bigl[J(Y)-k^2J(Y/k)\Bigr]<0,
\end{equation}
because $J(t)/t^2=\int_0^1u\,g(tu)\,du$ with $g(x)=x/\sinh x$ decreasing, so that $J(t)/t^2$ is decreasing and $J(Y)/Y^2<J(Y/k)/(Y/k)^2$. The limits follow from $\hat w(y)=8\ln(y/2)-4+O(y^2)$ at small $y$ and, with $\int_0^\infty x\ln\tanh\frac x2\,dx=-\tfrac74\zeta(3)$, $\hat w(y)=-28\zeta(3)/y^2+O(e^{-y})$ at large $y$.

For $(1,N-1)$ the terms $\delta m_{N-1}$ ($\lambda\simeq N$) and $\delta m_{(N-2)/2}$ ($\lambda\simeq N/2$) give
\begin{equation}
W_{\rm red}-W_{\rm irr}=N\Bigl[16\ln\tanh\frac Y4-16\ln\tanh\frac Y2\Bigr]+O(N^0)=N\varphi(Y),
\end{equation}
and with $t=\tanh\frac Y4$, $\tanh\frac Y2=2t/(1+t^2)$, $(1+t^2)/2=\cosh\frac Y2/(1+\cosh\frac Y2)$: $\varphi(Y)=-16\ln[1+1/\cosh\frac Y2]$, $\varphi(0)=-16\ln2$. The condition that the sphere is lower, $\Delta I^{(0)}+N\varphi>0$ with $\Delta I^{(0)}=N\,r^3(3r-2)/(8\varepsilon)$ at leading order, gives the bound quoted in Sec.~\ref{sec:dom}.

\textbf{Stationary points of a block sector.} For $k$ equal blocks, $c_{\rm tot}\simeq N^3/(4k^2)$, so that with $s=\sigma\kappa$ and $\hat f(\sigma)=\tfrac12\sigma^4-\tfrac23\sigma^3-\tfrac14\eta\sigma^2$,
\begin{equation}
I^{(0)}+W^{(1)}=\frac{N^2}{4k^2\varepsilon}\hat f(\sigma)+N^2\hat w\Bigl(\frac{\sigma y}k\Bigr).
\end{equation}
With $(y/k)\,\hat w'(\sigma y/k)\,\sigma=16J(\sigma y/k)/(\sigma y/k)^2$ the condition $\partial_\sigma(\,\cdot\,)=0$, multiplied by $\sigma$, is Eq.~\eqref{eq:exist} with $\varepsilon\to k^2\varepsilon$ and $y\to y/k$. Writing it as $g(\sigma;x)=k^2\varepsilon$ with
\begin{equation}
g(\sigma;x)=\sigma^2\Bigl[2\sigma(1-\sigma)+\frac\eta2\Bigr]\frac{z^2}{64J(z)},\qquad z=\sigma x,\quad x=y/k,
\end{equation}
one has $g>0$ on $(0,r)$ and $g=0$ at $\sigma=0$ and at $\sigma=r$ (where $2\sigma(1-\sigma)+\eta/2=0$ since $\eta=4r(r-1)$), so that there are two roots if $k^2\varepsilon<\varepsilon_{\rm exist}(x;\eta)=\max g$ and none above. For $\eta=0$: $g=\sigma^3(1-\sigma)/16$ at $x\to0$, with the maximum $27/4096$ at $\sigma=3/4$, and $g=\sigma^5(1-\sigma)x^2/[112\zeta(3)]$ at $x\to\infty$, with the maximum $(5/6)^5x^2/[672\zeta(3)]$ at $\sigma=5/6$. For general $\eta$, $g=\sigma^2[2\sigma(1-\sigma)+\eta/2]/32$ at $x\to0$, with the maximum at $\sigma=(3+\bar s)/8$, $\bar s=\sqrt{9+8\eta}$, so that $\varepsilon_{\rm exist}(0;\eta)=(3+\bar s)^3(\bar s-1)/65536$. At fixed $\sigma$, $g$ increases with $x$ because $z^2/J(z)$ increases with $z$, and with $\eta$ through the bracket; since $g(\sigma;\eta)\ge g(\sigma;0)>0$ on $(0,1)$, $\varepsilon_{\rm exist}(x;\eta)\ge\varepsilon_{\rm exist}(x;0)\ge\varepsilon_{\rm exist}(0;0)=27/4096$.

\textbf{Proof of Eq.~\eqref{eq:ordering}.} Let $C=r^3(3r-2)$, $X=Y/k$, $M(\eta)=\max_{0\le\sigma\le r}\sigma^2[2\sigma(1-\sigma)+\eta/2]$. (i) Since $J(t)/t^2$ decreases, $z^2/J(z)$ increases with $z$. (ii) $-\psi_k(Y)=\int_X^Y16J(t)\,t^{-3}dt\le16\ln k\,J(X)/X^2$, because $J(t)/t^2\le J(X)/X^2$ for $t\ge X$. (iii) For $\sigma\le r$, $z=\sigma y/k\le ry/k=X$, so that $g(\sigma;y/k)\le M\,X^2/[64J(X)]$ and $\varepsilon_{\rm exist}(y/k;\eta)\le M\,X^2/[64J(X)]$. With $\varepsilon_k=C(1-k^{-2})/[24(-\psi_k)]$ this gives
\begin{equation}
\frac{k^2\varepsilon_k}{\varepsilon_{\rm exist}(y/k;\eta)}\ge\frac{C\,(k^2-1)}{6\,M\ln k}.
\end{equation}
(iv) Since $\max_\sigma2\sigma(1-\sigma)=\tfrac12$ and $1+\eta=(2r-1)^2$, $M\le\tfrac12r^2(2r-1)^2$, so that $C/M\ge2r(3r-2)/(2r-1)^2\equiv\phi(r)$; $\phi'(r)=4(1-r)/(2r-1)^3\le0$ for $r\ge1$, hence $\phi(r)\ge\phi(2)=16/9$ for $1\le r<2$ ($\eta<8$). (v) $(k^2-1)/\ln k$ increases with $k$ ($\tfrac{d}{dk}$ has the sign of $2k^2\ln k-k^2+1>0$), so its minimum is at $k=2$, and the ratio is at least $\tfrac{16}9\cdot\tfrac3{6\ln2}=\tfrac8{9\ln2}$. The bound of step~(iii) is attained at $Y\to0$.

\textbf{The split $(1,N-1)$ for $\eta<0$.} We now compare both sectors at the one-loop saddle $\sigma_s(y)$ of the sphere, for $-1<\eta<0$. The shift of the radius of $(1,N-1)$ relative to the sphere is of order $1/N$ and changes the difference of the actions only at $O(N^0)$. With $c(n)=n(n^2-1)/4$ one has $c(N)-c(N-1)-c(1)=\tfrac34N(N-1)$, so that $I^{(0)}_{\rm red}-I^{(0)}_{\rm irr}=-3N\hat f(\sigma)/(4\varepsilon)+O(N^0)$, and the sphere is lower if and only if
\begin{equation}
Q=-\frac{3\hat f(\sigma_s)}{4\varepsilon}+\varphi(\sigma_sy)>0 .
\end{equation}
In the corner $y\to0$, $\varepsilon\to\varepsilon_{\rm exist}(0;\eta)$ one has $\sigma_s\to\sigma_*=(3+\bar s)/8$ and, using $\eta=8\sigma_*^2-6\sigma_*$, $\hat f(\sigma_*)=\sigma_*^3(5-9\sigma_*)/6=-(3+\bar s)^3(9\bar s-13)/24576$. With $\varepsilon_{\rm exist}(0;\eta)$ above and $\varphi(0)=-16\ln2$,
\begin{equation}
Q\to Q_*=\frac{2(9\bar s-13)}{\bar s-1}-16\ln2 .
\end{equation}
$Q_*$ increases with $\bar s$ and vanishes at $\bar s=s_c$, i.e.\ at
\begin{equation}
\eta_c=\frac{s_c^2-9}{8},\qquad s_c=\frac{13-8\ln2}{9-8\ln2},\qquad\eta_c\simeq-0.543 .
\label{eq:etac}
\end{equation}
For $-1<\eta<\eta_c$ one has $Q_*<0$, so that by continuity the split $(1,N-1)$ has the lower action in a region of $(y,\varepsilon)$ in which the saddle of the sphere exists.

\textbf{Relative positions.} Shift one torus direction by $A_m=\mathrm{diag}(c_1\mathbf 1_{n_1},c_2\mathbf 1_{n_2})$, $n_1c_1+n_2c_2=0$, $d=c_1-c_2$. Since $c$ commutes with the block-diagonal sphere background, $F_{mM}=0$; for the off-diagonal blocks $P_m\to d$, so that every bosonic and ghost eigenvalue is shifted, $\omega^2\to\omega^2+d^2$, and likewise $\Omega^2\to\Omega^2+d^2$ for the squared fermionic operator, with the masses unchanged; the diagonal blocks are not affected. The classical action changes only through the mass term, $\tfrac u2\mu_m^2\sum_an_ac_a^2=\tfrac u2\mu_m^2\,(n_1n_2/N)\,d^2$, with $\mu_m^2=\tfrac23\mu^2=-\eta\kappa^2/3$. For $(1,N-1)$ and $d=\alpha_+N\rho$ this is $-\eta r^2N\rho^2/(6\varepsilon)$ for each of the six torus directions ($u\kappa^4N=1/\varepsilon$). The off-diagonal multiplets of $(1,N-1)$ are two ordered pairs with $l=(N-2)/2\simeq N/2$, so that in the scaling regime
\begin{equation}
V(\rho)=N\Bigl[16\ln\tanh\Bigl(\frac Y2\sqrt{\tfrac14+\rho^2}\Bigr)-\frac{\eta r^2}{6\varepsilon}\rho^2\Bigr]+O(N^0),
\end{equation}
and, with $d\ln\tanh q/dq=2/\sinh2q$ and $q=Y/4+Y\rho^2/2+O(\rho^4)$, the curvature Eq.~\eqref{eq:curv}. Its sign gives $\varepsilon_{\rm stab}(Y)=\eta r^2\sinh(Y/2)/(96Y)$, which increases with $Y$ and is $\eta r^2/192$ at $Y\to0$. The first term of $V$ is bounded and the second is not, so that $V\to-\infty$ at large $\rho$ for every $\eta>0$. For the spatial directions the shift mixes with the rotations and is not treated; the exact statement at $\rho=0$ is $\omega^2_{0,1}=\mu^2$ of Eq.~\eqref{eq:omega}. The relative holonomies are compact and are not treated either.

\end{document}